\documentclass[letterpaper,10pt,journal,web]{ieeecolor}
\usepackage{generic}
\usepackage{amsmath,amssymb}
\usepackage{amsfonts}

\let\labelindent\relax  
\usepackage{enumitem}
\usepackage{verbatim}
\usepackage{cite}       
\usepackage{subcaption}
\usepackage{graphicx}

\usepackage{hyperref}
\hypersetup{
  colorlinks    = true, 
  urlcolor      = blue, 
  linkcolor     = blue, 
  citecolor     = red   
}

\newtheorem{assumption}{Assumption}
\newtheorem{theorem}{Theorem}
\newtheorem{lemma}{Lemma}
\newtheorem{proposition}{Proposition}
\newtheorem{corollary}{Corollary}
\newtheorem{definition}{Definition}
\newtheorem{problem}{Problem}
\newtheorem{remark}{Remark}

\newcommand{\RR}{\mathbb{R}}
\newcommand{\ZZ}{\mathbb{Z}}

\newcommand{\cB}{\mathcal{B}}

\newcommand{\cK}{\mathcal{K}}
\newcommand{\cL}{\mathcal{L}}
\newcommand{\cLinf}{\mathcal{L}_{\infty}}

\newcommand{\cS}{\mathcal{S}}

\newcommand{\cU}{\mathcal{U}}
\newcommand{\cV}{\mathcal{V}}
\newcommand{\cW}{\mathcal{W}}

\newcommand{\im}{_\text{im}}
\newcommand{\pe}{_\text{pe}}

\newcommand{\pr}{_{\perp}}
\newcommand{\inv}{^{-1}}
\newcommand{\x}{\times}
\newcommand{\T}{^{\intercal}}
\newcommand{\tol}{_\text{tol}}

\newcommand{\0}{_{\circ}}

\newcommand{\veps}{\varepsilon}
\newcommand{\vsigma}{\varsigma}

\newcommand{\al}{\alpha}

\newcommand{\Omegat}{\tilde{\Omega}}

\newcommand{\psih}{\hat{\psi}}
\newcommand{\psit}{\tilde{\psi}}

\newcommand{\Sigt}{\tilde{\Sigma}}

\newcommand{\wt}{\tilde{w}}

\newcommand{\AVG}[1]{\lim_{T \to \infty} \frac{1}{T} \int_{t_0}^{t_0 + T} #1 \,d\tau}

\newcommand\tqed{\leavevmode\unskip\penalty9999 \hbox{}\nobreak\hfill\quad\hbox{$\triangleleft$}}
\newcommand{\dqed}{\leavevmode\unskip\penalty9999 \hbox{}\nobreak\hfill\quad\hbox{$\diamond$}}
\newcommand{\rqed}{\leavevmode\unskip\penalty9999 \hbox{}\nobreak\hfill\quad\hbox{$\triangleright$}}

\makeatletter
\newcommand{\pushright}[1]{\ifmeasuring@#1\else\omit\hfill$\displaystyle#1$\fi\ignorespaces}
\newcommand{\pushleft}[1]{\ifmeasuring@#1\else\omit$\displaystyle#1$\hfill\fi\ignorespaces}
\makeatother

\definecolor{orange}{rgb}{1.0,0.5,0.0} 
\definecolor{purple}{rgb}{0.6745, 0.5098, 1.0000}

\DeclareMathOperator{\diag}{diag}
\DeclareMathOperator{\dist}{dist}

\DeclareMathOperator{\rank}{rank}
\DeclareMathOperator{\Img}{Im}
\DeclareMathOperator{\Ker}{Ker}
\DeclareMathOperator{\pinv}{pinv}

\DeclareMathOperator{\thresh}{thresh}

\newcommand{\cKp}{\mathcal{K}^{\perp}}
\newcommand{\cUp}{\mathcal{U}^{\perp}}
\newcommand{\cVp}{\mathcal{V}^{\perp}}
\newcommand{\cWp}{\mathcal{W}^{\perp}}
\newcommand{\cSp}{\mathcal{S}^{\perp}}
\newcommand{\cWs}{\mathcal{W}^{\star}}

\newcommand{\psim}{\psi_{\min}}

\newcommand{\aux}{_\text{aux}}
\newcommand{\cpg}{_\text{cpg}}

\begin{document}

\title{Adaptive Load Balancing with Quadratic Cost: Extended Version}
\author{
    Erick Mejia Uzeda\authorrefmark{1}\authorrefmark{2} 
    and 
    Mireille E. Broucke\authorrefmark{1}\authorrefmark{3}
    \thanks{\authorrefmark{1}Supported by the Natural Sciences and Engineering Research Council of Canada (NSERC). Electrical and Computer Engineering, University of Toronto, Toronto ON Canada.}%
    \thanks{\authorrefmark{2}Email: {\tt erick.mejiauzeda@mail.utoronto.ca}}%
    \thanks{\authorrefmark{3}Email: {\tt broucke@control.utoronto.ca}}%
}

\maketitle

\pagestyle{empty}
\thispagestyle{empty}

\begin{abstract}
    When a persistent excitation (PE) condition fails due to redundant information across regressor components, a deleterious situation arises in which the steady-state parameter recovered by
    adaptation laws is ambiguous. This paper presents the adaptive load balancing (ALB) problem, whose aim is to resolve this ambiguity by placing a cost on the steady-state parameter.
    We propose a modified gradient law that solves ALB in the case of a quadratic cost, proving parameter convergence, exponential stability, and robustness without a PE condition.
    Several applications are given to showcase the potential of ALB.
\end{abstract}


\section{Introduction}

The paper introduces a framework for {\em adaptive load balancing} (ALB), when either a lack of persistent excitation (PE) of a regressor or overparameterization leads to the possibility of a non-unique steady-state of the adapted parameter, a condition well-known to be associated with lack of robustness in adaptive control \cite{IOANNOU12}. We turn this problem on its head, exploiting the additional degrees of freedom made available by a lack of PE to incorporate the selection of a steady-state parameter as part of a control specification. This control specification allows adaptive control designers to trade off the control effort of different control inputs, the reliability of different regressor sources, prior knowledge about the ideal parameter, as well as other specifications. The paper focuses on quantifying the tradeoff in terms of a quadratic cost on the steady-state of the adapted parameter.


Precursors of ALB arise in the classical control literature. The problem can be traced to the Wiener filtering problem when the Wiener-Hopf normal equations $R_{xx} \theta = R_{xd}$ have an infinite number of solutions $\theta$ because the autocovariance $R_{xx}$ of the measured signal $x$ does not have full rank \cite{MCLERNON09}. A mechanism to single out a unique solution can be achieved by regularizing the cost associated with a gradient law or by using recursive least squares. 
ALB relates to partial parameter convergence in system identification \cite{IOANNOU12,SASTRY89}. When a regressor is not PE, the set of parameters for which the adaptive observer output matches the plant output forms an affine set defined in terms of the image of the autocovariance of the regressor. It is shown in \cite[Theorem~5.2.5]{IOANNOU12} and \cite[Theorem~2.74]{SASTRY89} that the projection of the adapted parameter onto the image of the autocovariance converges to the projection of the true parameter onto the same subspace. This leaves open the selection of a unique steady-state parameter, a matter that can be resolved by introducing a steady-state cost on the parameter.
Similar concerns arise in model reference adaptive control. The paper \cite{TAO88} shows that the space of parameters for which the overparameterized plant model and reference model are matched forms an algebraic variety. The adaptive law steers the estimated parameters to this variety, but there is no mechanism to select a specific parameter within this set. 

ALB has ties to the literature on overparameterization
\cite{KRSTIC95,WEITIAN01,BELEZNAY03,NETTO06,ORTEGA21,GLU24}, where the goal has generally been to avoid it. ALB provides a mechanism to leave the overparameterization in place by working with modified parameter adaptation laws that remove the ambiguity in the steady-state adapted parameter. The benefits of overparameterization have been noted before, including improved transient response \cite{WEITIAN01,BELEZNAY03} and the ability to preserve geographical information about regressor sources   \cite{AZZOLLINI23}.
ALB also has connections with directional forgetting in discrete time recursive least squares \cite{GOEL20,LAI24}. In these methods, parameter estimates may be forgotten in certain directions, depending on whether new information is available in the regressor. ALB addresses a related context for continuous time gradient laws which are modified to forget parameters according to a steady-state quadratic cost.

ALB is related to {\em optimal steady-state control} (OSS) or {\em feedback optimization}, since such problems regard optimizing the steady-state  \cite{LAWRENCE21,COLOMBINO20,HAUSWIRTH24}. In both OSS and ALB, a specific feasible steady-state condition is isolated by online minimization of a cost function using some form of gradient algorithm. 
OSS is generally formulated for systems subject to constant disturbances, and the optimization problem is posed over an affine space of feasible steady-state input-output pairs.
Instead, in ALB the requirement of zero steady-state error gives rise to an affine space of feasible steady-state parameters. We work with a scalar static error model, primarily for conciseness and clarity of exposition. However, the extension to dynamic and MIMO error models is an important next step of the research.
ALB also complements the work of \cite{BOFFI21} on implicit regularization, describing how certain adaptive laws regularize parameters. By imposing a desired steady-state behavior at the control design phase, ALB serves as a framework to perform explicit regularization. A key feature of ALB is that its regularizing effect does not hinder error regulation.

ALB has implications for problems of input redundancy and control allocation 
\cite{HARKEGARD05,LUO05,ZACCARIAN09,CRISTOFARO14,TOHIDI17,BERNHARD20}. The goal in these problems is to balance the usage of actuators for safety, power consumption, and/or actuator limits. The allocation problem is generally solved by non-adaptive means by exploiting the non-trivial kernel of the system's input matrix; however \cite{TOHIDI17} develops an adaptive method using a gradient law. ALB may be viewed as a counterpart to this work, by allowing designers to assign a quadratic cost on steady-state input components in terms of adapted control parameters. 

Finally, ALB finds precursors in our own work on parameter forgetting using the $\mu$-modification \cite{MEJIA23_SCL, MEJIA23_ARC, MEJIA25_TAC}.
Whereas the $\mu$-modification minimizes the Euclidean norm of the steady-state parameter, in ALB we allow a general (possibly only positive semi-definite) quadratic cost on the steady-state parameter.
In order to solve this more general problem, we bootstrap from the original $\mu$-modification design \cite{MEJIA23_SCL, MEJIA23_ARC, MEJIA25_TAC} along three directions: 
(i) we extend the subspace estimator to deal with quadratic weights; 
(ii) we modify the gradient law to account for nominal parameter estimates and oblique projection maps; 
(iii) we employ strict Lyapunov functions for the stability analysis.
Overall, these extensions offer enhanced flexibility to assign optimal steady-state conditions for adaptive controllers.

\subsection{Contributions}

Section~\ref{sec:prelims} presents the requisite geometric machinery,
tools from matrix perturbation theory, the construction of a strict Lyapunov function in adaptive control, and PE subspaces \cite{MEJIA25_TAC,MEJIA25_LCSS}.
The steady-state optimization problem considered is formulated in Section~\ref{sec:ALB}, and Section~\ref{sec:ALB:Q} characterizes the optimizers of these problems.
In addition to Problem~\ref{prob:ALB-Q} itself, there are three more key contributions of the paper. The first is found in Section~\ref{sec:mumod} in the form of an idealized modified gradient law that solves ALB, with supporting Theorems~\ref{thm:mumod0:GES}~and~\ref{thm:mumod0}.
It highlights how geometric constraints can be embedded into a forgetting term based on PE subspaces.
The second contribution, presented in Section~\ref{sec:implementation}, focuses on implementation. It shows how to construct a subspace estimator for cost matrices that may not be positive definite with the help of Lemma~\ref{lem:obliques_to_orth}.
The third contribution is found in Section~\ref{sec:main}, where we combine the subspace estimator with the modified gradient law to obtain the final design. Our main theorem on robustness (Theorem~\ref{thm:main}) says that convergence to the optimal steady-state and error regulation are improved as the perturbation is made arbitrarily small. This property is not available with classical robust modifications \cite[Chapter~8]{IOANNOU12}. Finally, Section~\ref{sec:applications} works through several applications in the areas of controller prioritization, prior knowledge retention, balancing performance tradeoffs, and robustness. Unless stated otherwise, all proofs are found in Section~\ref{sec:proofs}.

\section{Mathematical Preliminaries}
\label{sec:prelims}

The orthogonal complement of a set $\cV \subseteq \RR^q$ is a subspace, denoted as $\cV^{\perp}$. When two subspaces $\cV_1, \cV_2$ are independent, we denote their sum as $\cV_1 \oplus \cV_2$.
The proof of the following is found in \cite[p.~22]{WONHAM85}.

\begin{proposition} \label{prop:LA:perp_sum}
    Let $\cV_1,\, \cV_2 \subseteq \RR^q$ be subspaces. 
    Then $(\cV_1 + \cV_2)^{\perp} = \cV_1^{\perp} \cap \cV_2^{\perp}$.
    Moreover, if $\cV_1 \oplus \cV_2 = \RR^q$, then $\cV_1^{\perp} \oplus \cV_2^{\perp} = \RR^q$.
    \dqed
\end{proposition}

Given a subspace $\cV$, its orthogonal projection matrix is denoted $\Pi_{\cV}^{\cV^{\perp}}$. It is both idempotent and symmetric.  
Consider $V \in \RR^{q \x p}$ such that $\cV := \Img(V)$ and let $V^{\dagger}$ denote the matrix pseudoinverse. Then $\Pi_{\cV}^{\cVp} = V V^{\dagger}$ by \cite[Theorem~1.3]{STEWART90}. Recall that if, additionally, $V$ has full column rank, then  $V^{\dagger} = (V\T V)\inv V\T$.
Given $Q \succeq 0$, we say $v_1,\, v_2 \in \RR^q$ are $Q$-orthogonal if $v_1\T Q v_2 = 0$. Two subspaces $\cV_1,\, \cV_2$ are $Q$-orthogonal if every $v_1 \in \cV_1$ and $v_2 \in \cV_2$ are $Q$-orthogonal. Let $\cV \subseteq \RR^q$ be a subspace and let $Q \succeq 0$. 
The set $(Q \cV)^{\perp} = \{\, u \in \RR^q ~:~ u\T Q v = 0 \text{ for all } v \in \cV \,\}$ is the {\em $Q$-orthogonal complement of $\cV$}.
The $Q$-orthogonal complement is always a subspace by linearity of $(v_1, v_2) \mapsto v_1\T Q v_2$ in each argument. Generally $(Q \cV)^{\perp} \neq Q \cV^{\perp}$. 

\begin{proposition} \label{prop:LA:Q_comp}
Let $\cV \subseteq \RR^q$ be a subspace and let $Q \succeq 0$. 
    \begin{enumerate}[label=\alph*), leftmargin=*]
        \item \label{prop:LA:Q_indep:independent}
        $\cV + (Q \cV)^{\perp} = \RR^q$ and $\cV \cap Q \cV^{\perp} = \{\, 0 \,\}$.
        \item \label{prop:LA:Q_comp:containement}
        Set $\cU$ is $Q$-orthogonal to $\cV$ if and only if $\cU \subseteq (Q \cV)^{\perp}$;
        \item \label{prop:LA:Q_comp:completion}
        There exists a (possibly non-unique) subspace $\cU$ that is $Q$-orthogonal to $\cV$ and $\cV \oplus \cU = \RR^q$;
        \item \label{prop:LA:Q_comp:contain2}
        Let $\cU$ be a subspace. If $Q \cUp \subseteq \cV$ then $Q \cVp \subseteq \cU$;
        \item \label{prop:LA:Q_comp:Qpd}
        If $Q \succ 0$ then $(Q \cV)^{\perp} = Q\inv \cV^{\perp}$, $\cV \oplus Q\inv \cV^{\perp} = \RR^q$.
        \dqed
    \end{enumerate}
\end{proposition}

Next, consider $\cV_1 \oplus \cV_2 = \RR^q$ and let $v = v_1 + v_2$ with $v_i \in \cV_i$. The {\em projection on $\cV_1$ along $\cV_2$}, also called an {\em oblique projection}, is the unique matrix $\Pi_{\cV_1}^{\cV_2} \in \RR^{q \x q}$ such that $v_1 = \Pi_{\cV_1}^{\cV_2} v$. It is idempotent, but need not be symmetric. The result below is from \cite{YANAI11}.

\begin{proposition}
    \label{prop:LA:proj:props}
    Consider $\cV_1 \oplus \cV_2 = \RR^q$. 
    \begin{enumerate}[label=\alph*), leftmargin=*]
        \item \label{prop:LA:proj:props:ImgKer}
        $\Img(\Pi_{\cV_1}^{\cV_2}) = \cV_1$ and $\Ker(\Pi_{\cV_1}^{\cV_2}) = \cV_2$;
        \item \label{prop:LA:proj:props:sum_I}
        $I = \Pi_{\cV_1}^{\cV_2} + \Pi_{\cV_2}^{\cV_1}$;
        \item \label{prop:LA:proj:props:idempotence}
        $(\Pi_{\cV_1}^{\cV_2})^2 = \Pi_{\cV_1}^{\cV_2}$;
        \item \label{prop:LA:proj:props:transpose}
        $(\Pi_{\cV_1}^{\cV_2})\T = \Pi_{\cV_2^{\perp}}^{\cV_1^{\perp}}$.
        \dqed
    \end{enumerate}
\end{proposition}

For a subspace $\cV \subseteq \RR^q$, recall that $U_{\cV} \in \RR^{q \x \dim(\cV)}$ with full column rank satisfying $\Img(U_{\cV}) = \cV$ is called an {\em insertion map of $\cV$} \cite{WONHAM85}. Let $D_{\cV} \in \RR^{(q - \dim(\cV)) \x q}$ be such that $D_{\cV}\T$ is an insertion map of $\cV^{\perp}$. By the fundamental theorem of linear algebra, 
$\Ker(D_{\cV}) = \Img(D_{\cV}\T)^{\perp} = (\cV^{\perp})^{\perp} = \cV$. We have
\begin{enumerate}[label=(P\arabic*)]
    \item \label{itm:proj:P1}
    $\Img(U_{\cV}) = \cV$ and $\Ker(U_{\cV}) = \{\, 0 \,\}$;
    \item \label{itm:proj:P2}
    $\Img(D_{\cV}) = \RR^{q - \dim(\cV)}$ and $\Ker(D_{\cV}) = \cV$.
\end{enumerate}

Consider $\cV_1 \oplus \cV_2 = \RR^q$ and let $(U_{\cV_1}, D_{\cV_2})$ satisfy \ref{itm:proj:P1}-\ref{itm:proj:P2}. For $D_{\cV_2}$ to behave like a left inverse of $U_{\cV_1}$, 
we seek the further property
\begin{enumerate}[label=(P\arabic*)]
    \setcounter{enumi}{2}
    \item \label{itm:proj:P3}
    $D_{\cV_2} U_{\cV_1} = I$.
\end{enumerate}

\begin{definition}
    \label{def:LA:projPair}
    Consider $\cV_1 \oplus \cV_2 = \RR^q$. 
    We say $(U_{\cV_1}, D_{\cV_2})$ is a {\em projection pair on $\cV_1$ along $\cV_2$} if it satisfies \ref{itm:proj:P1}-\ref{itm:proj:P3}.
    \rqed
\end{definition}

\begin{remark}
    One can construct projection pairs from suitable insertion maps. Consider $\cW \oplus \cV = \RR^q$, and suppose we have insertion maps $U_{\cW},\, U_{\cVp}$ such that $\cW = \Img (U_{\cW})$ and $\cVp = \Img (U_{\cVp})$. A projection pair for $\cW$ along $\cV$ is given by
    $( U_{\cW}, D_{\cV} ) = ( U_{\cW} , ( U_{\cVp}\T  U_{\cW} )\inv U_{\cVp}\T )$
    \tqed
\end{remark}

\begin{proposition} \label{prop:LA:projPair:props}
    Consider $\cV_1 \oplus \cV_2 = \RR^q$.
    Let $(U_{\cV_1}, D_{\cV_2})$ be a projection pair on $\cV_1$ along $\cV_2$ and let $(U_{\cV_2}, D_{\cV_1})$ be a projection pair on $\cV_2$ along $\cV_1$. Then
    \begin{enumerate}[label=\alph*), leftmargin=*]
        \item \label{prop:LA:projPair:props:inv}
        $\begin{bmatrix}
            U_{\cV_1} & U_{\cV_2}
        \end{bmatrix}\inv = 
        \begin{bmatrix}
             D_{\cV_2} \\ D_{\cV_1}
        \end{bmatrix}$;
        \item \label{prop:LA:projPair:props:proj}
        $\Pi_{\cV_1}^{\cV_2} = U_{\cV_1} D_{\cV_2}$;
        \item \label{prop:LA:projPair:props:transpose}
        $(U_{\cV_2^{\perp}}, D_{\cV_1^{\perp}}) := (D_{\cV_2}\T, U_{\cV_1}\T)$ is a projection pair on $\cV_2^{\perp}$ along $\cV_1^{\perp}$.
        \dqed
    \end{enumerate}
\end{proposition}

Let $\sigma_{\min}(M)$ denote the smallest non-zero singular value of matrix $M$. If $M = 0$, then $\sigma_{\min}(M) = \infty$.
The following is a useful result for dealing with subspaces generated by positive semi-definite matrices.

\begin{proposition} \label{prop:PSD_sum}
    Let $M_1,\, M_2 \succeq 0$.
    Then $\Img(M_1 + M_2) = \Img(M_1) + \Img(M_2)$ and $\Ker(M_1 + M_2) = \Ker(M_1) \cap \Ker(M_2)$.
    \dqed
\end{proposition}

Finally, we have a result regarding thresholding singular values.

\begin{lemma} \label{lem:thresh}
    Let $A,\, \Delta \in \RR^{q_1 \x q_2}$.
    Let $\thresh_{\geq}(M; \vsigma)$ denote the matrix obtained by leaving the singular values of $M$ that are greater than or equal to $\vsigma$ unchanged while setting the rest to zero.
    Then for all $\vsigma \in (0, \sigma_{\min}(A))$ we have
    \begin{align*}
        \| \thresh_{\geq}(A + \Delta; \vsigma) - A \|
        &\leq
        c(\vsigma) \| \Delta \|
    \end{align*}
    where $c(\vsigma) := 1 + \vsigma / \min\{\, \vsigma, \sigma_{\min}(A) - \vsigma \,\}$.
    \dqed
\end{lemma}

\begin{remark}
    Our computational machinery using projection pairs and oblique projections is related to the computations underpinning linear geometric control \cite{WONHAM85}, where the emphasis is on manipulating subspaces using insertion and natural projection maps. In a landmark paper, Moore argued that all computations of linear geometric control (as well as Kalman decompositions) should be performed robustly using the SVD  \cite{MOORE81}. As such, our computational machinery goes beyond the more familiar geometric tools of \cite{WONHAM85} to incorporate such robust methods.
    \tqed
\end{remark}

\subsection{Lyapunov Analysis}

To prove GES we need to construct a strict Lyapunov function in the context of adaptive control.
The approach we take is based on Matrosov's Theorem \cite{LORIA02_CDC}, where a non-strict Lyapunov function (i.e., one with negative semi-definite Lie derivative) can be used to prove asymptotic stability with the help of an auxiliary function.
In fact, using the Mazenc construction \cite[Theorem~8.1]{MALISOFFMAZENC09} one can turn a non-strict Lyapunov function into a strict one using the auxiliary function. The auxiliary function we use is from \cite[Lemma~2]{LORIA19_AMCA}, presented for a model reference adaptive control setting.

\begin{proposition} \label{prop:Vaux}
    Suppose $w(t) \in \RR^q$ is bounded.
    Consider
    \begin{align*}
        V\aux(t, \psit)
        :=
        - \int_{t}^{\infty} {\rm e}^{t - \tau} (w\T(\tau) \psit)^2 \,d\tau
        \,.
    \end{align*}
    Then
    \begin{align*}
        | V\aux(t, \psit) |
        &\leq
        \| w \|_{\cLinf}^2 \| \psit \|^2
        \\
        \dot{V}\aux(t, \psit)
        &\leq
        0.5 V\aux(t, \psit) + (w\T(t) \psit)^2 + 2 \| w \|_{\cLinf}^2 \| \dot{\psit} \|^2
    \end{align*}
    where $\dot{V}\aux(\cdot)$ denotes its Lie derivative with respect to $\dot{\psit}$.
    \dqed
\end{proposition}

Recall that a regressor $w(t) \in \RR^q$ is {\em persistently exciting} (PE) if there exist constants $\beta\pe,\, T\pe > 0$ such that
\begin{align} \label{eq:PE}
    \frac{1}{T\pe} \int_{t}^{t + T\pe} w(\tau) w\T(\tau) \,d\tau \succeq \beta\pe I
\end{align}
for all $t \geq 0$. The auxiliary function $V\aux(t, \psit)$ provides a negative definite term in $\psit$ when $w(t)$ is PE.

\begin{proposition} \label{prop:Vaux:PE}
    Suppose $w(t) \in \RR^q$ is PE with constants $\beta\pe,\, T\pe > 0$ satisfying \eqref{eq:PE}.
    Then
    \begin{align*}
        \int_{t}^{\infty} {\rm e}^{t - \tau} (w\T(\tau) \psit)^2 \,d\tau
        \geq
        c\pe \| \psit \|^2
    \end{align*}
    for all $t \geq 0$, where $c\pe := ({\rm e}^{T\pe} - 1)\inv T\pe \beta\pe > 0$.
    \dqed
\end{proposition}

\subsection{PE Subspaces}
\label{sec:PE}

Lemma~6.5 of \cite{NARENDRA89} characterizes PE regressors as follows: a bounded regressor is PE if and only if $\al\T w(t)$ is PE for all non-zero $\al \in \RR^q$. Considering this characterization, we say $w(t)$ is {\em non-PE} if $\al\T w(t)$ is not PE for all $\al \in \RR^q$. Based on our prior analysis of when the PE definition is well-behaved, we restrict our attention to regular regressors \cite{MEJIA25_LCSS}.

\begin{definition}
    \label{def:PE:reg}
    We say $w(t) \in \RR^q$ is a {\em regular regressor} if it is bounded and its {\em non-PE set} 
    given by
    \begin{align} \label{eq:PE:nonPEset}
    \cWs &:= \{\, \al \in \RR^q ~:~ \al\T w(t) \text{ is not PE} \,\} 
    \end{align}
    is a subspace. 
    \rqed
\end{definition}

\begin{definition} \label{def:PEsub}
    Suppose $w(t) \in \RR^q$ is a regular regressor. 
    The {\em PE subspace of $w(t)$} is
    $\cW := (\cW^{\star})^{\perp}$. Its {\em degree of PE} is $q\pe := \dim(\cW)$.
    \rqed
\end{definition}

For a regular regressor, $\cW^{\star}$ is a subspace and thus $\cWs = \cWp$. As such, we can call $\cWs$ the {\em non-PE subspace of $w(t)$}. Henceforth we use $\cWp$ rather than $\cW^{\star}$ to refer to the non-PE subspace of $w(t)$.
In prior work the PE subspace was defined in terms of the autocorrelation matrix
\begin{align*}
    R[w]
    &:=
    \AVG{ w(\tau) w\T(\tau) }
\end{align*}
when it exists (also known as the autocovariance matrix $R_w(0)$). The following result shows that both definitions of the PE subspace are consistent.

\begin{proposition} \label{prop:autocorrelation}
    Suppose $w(t)$ satisfies \cite[Assumption~1]{MEJIA25_TAC}.
    Then $\cW^{\star} = \Ker(R[w])$ and $\cW = \Img(R[w])$.
    \dqed
\end{proposition}

A fundamental result is the PE decomposition, which geometrically characterizes the inherent excitation of a regular regressor. Its proof is in \cite[Theorem~2]{MEJIA25_LCSS}.

\begin{theorem}[PE Decomposition] \label{thm:PEdecomp}
    Suppose $w(t) \in \RR^q$ is a regular regressor.
    Let $\cW$ denote the PE subspace of $w(t)$ and let $q\pe$ denote its degree of PE. Then for any $\cV$ such that $\cW \oplus \cV = \RR^q$ we have 
    \begin{align} 
        \nonumber
        w(t)
        = \Pi_{\cW}^{\cV} w(t) + \Pi_{\cV}^{\cW} w
        &= U_{\cW} D_{\cV} w(t) + U_{\cV} D_{\cW} w(t) \\
        \label{eq:PEdecomp}
        &=: U_{\cW} w\pe + U_{\cV} w\pr
        \,,
    \end{align}
    where $w\pe(t) \in \RR^{q\pe}$ is PE and $w\pr(t) \in \RR^{q - q\pe}$ is non-PE.
    \dqed
\end{theorem}

\begin{figure}
    \centering
    \includegraphics[width=0.9\linewidth]{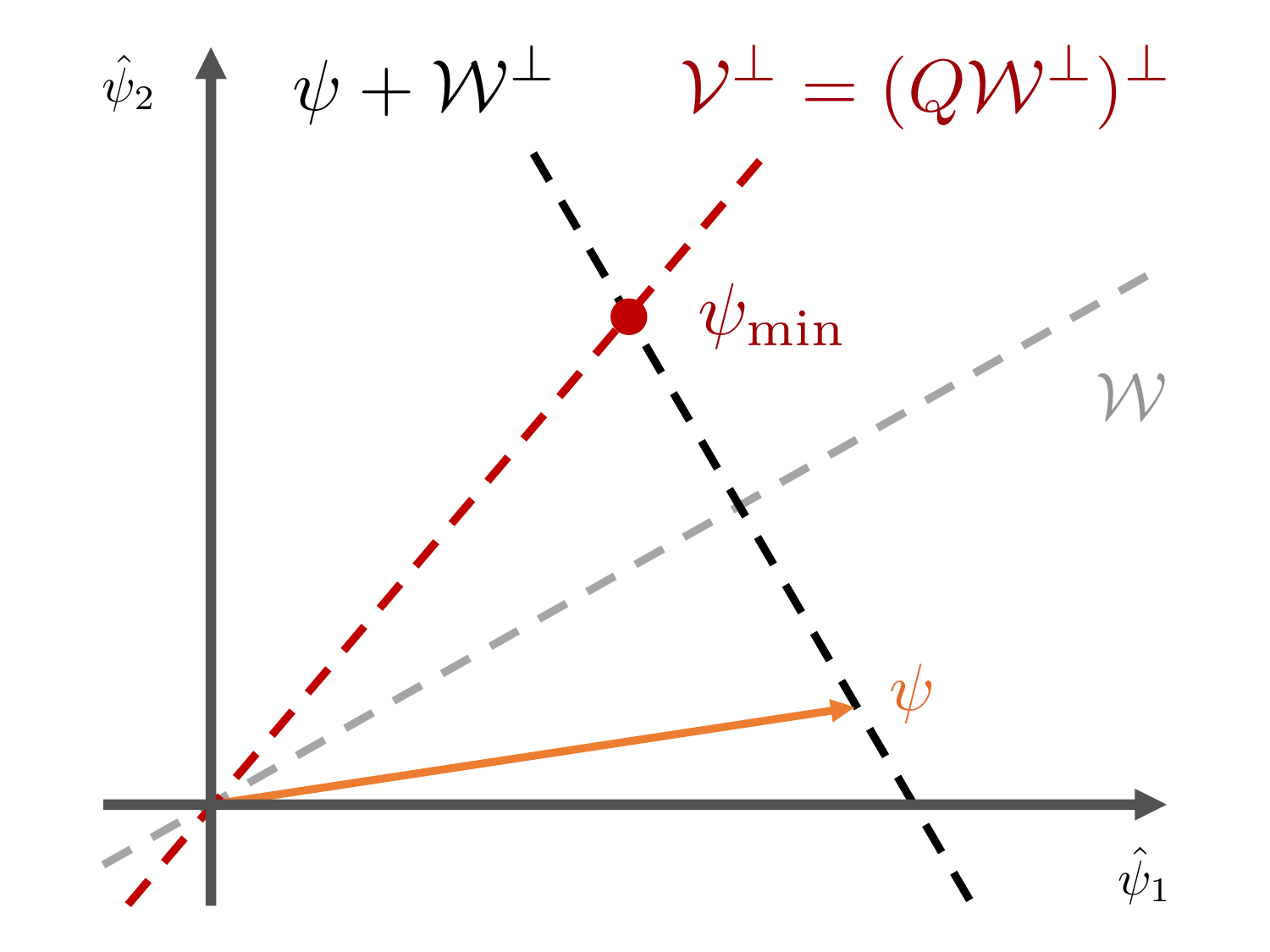}
    \caption{Application of the PE decomposition to minimize the quadratic cost $J(\theta) = \theta\T Q \theta$ with $Q \succ 0$. Given the PE subspace $\cW$, the correct choice of complementary subspace is $\cV = Q \cWp$. The minimizer $\psim$ is then found at the intersection of $\cVp$ and $\psi + \cWp$.}
    \label{fig:Geo}
\end{figure}

In our earlier work \cite{MEJIA23_SCL,MEJIA25_TAC} the PE decomposition was with respect to an orthogonal decomposition $\cW \oplus \cWp = \RR^q$. Theorem~\ref{thm:PEdecomp} generalizes the PE decomposition to work with any subspace $\cV$ complementary to $\cW$. This additional degree of freedom ultimately provides the maneuverability to place a quadratic cost on the steady-state of the adapted parameter as depicted in Figure~\ref{fig:Geo}. Because $\cV$ is any complementary space, it means that the PE properties of $w\pe(t)$ (in terms of constants satisfying \eqref{eq:PE}) depend on the choice of $\cV$. To be able to quantify the amount of excitation available on the PE subspace without specifying $\cV$, we define PE constants in \eqref{eq:PE} for $w\pe(t)$ with the canonical choice $\cV = \cWp$. Note that PE constants are not unique.

\begin{definition} \label{def:PEconst}
    Suppose $w(t) \in \RR^q$ is a regular regressor.
    Let $\cW$ denote the PE subspace of $w(t)$.
    We say $(\beta\pe,\, T\pe)$ are {\em PE constants of $w(t)$} if $\beta\pe,\, T\pe > 0$ and
    \begin{align*}
        \frac{1}{T\pe} \int_{t}^{t + T\pe} (\Pi_{\cW}^{\cWp} w)(\tau) (\Pi_{\cW}^{\cWp} w)\T(\tau) \,d\tau
        \succeq
        \beta\pe \Pi_{\cW}^{\cWp}
    \end{align*}
    for all $t \geq 0$.
    \rqed
\end{definition}

We conclude this section with an additional regularity assumption from \cite{MEJIA25_LCSS} stating that non-PE regressors are vanishing, thereby ruling out pathological regressors. Indeed, Assumption~\ref{as:woPE_vanish} implies $w(t)$ is a regular regressor, as shown in \cite[Theorem~5]{MEJIA25_LCSS}. 

\begin{assumption} \label{as:woPE_vanish}
The regressor $w(t) \in \RR^q$ is bounded, uniformly piecewise continuous (see \cite[Definition~7]{MEJIA25_LCSS}), and for any $\al \in \RR^q$ we have $\al\T w(t)$ is not PE implies that $\al\T w(t) \to 0$.
\rqed
\end{assumption}

\section{Problem Statement}
\label{sec:ALB}

We explore an adaptive control problem stated, for pedagogical reasons, in terms of the 
{\em static error model} 
\begin{align}
    \label{eq:errormodel}
    e(t) &:= u(t) - d(t) = w\T(t) \psih(t) - w\T(t) \psi \,,
\end{align}
where $e(t) \in \RR$ is the error, $d(t) \in \RR$ is often taken to be a disturbance, $u(t) \in \RR$ is the control input, $\psi \in \RR^q$ is an unknown parameter, $\psih(t) \in \RR^q$ is an adapted 
parameter, and $w(t) \in \RR^q$ is a known regressor. We consider $d(t)$ and $u(t)$ to be partitioned as 
\begin{align*}
    d(t)
    &= 
    w\T(t) \psi
    = 
    \sum_i w_i\T(t) \psi_i
    \\
    u(t)
    &= 
    w\T(t) \psih(t)
    =
    \sum_i w_i\T(t) \psih_i(t)
\end{align*}
where $\psi_i,\, \psih_i(t),\, w_i(t)\in \RR^{q_i}$ and $q = \sum_i q_i$. There are several possible interpretations for the choice of partition. First, one may interpret the components 
$d_i(t) := w_i\T(t) \psi_i$ as distinct disturbance sources arising from possibly distributed locations in a control system. Second, the components $w_i(t)$ may correspond to distinct regressor sources; therefore possessing distinct properties with regard to (unmodeled) time delays, noise, etc. Third, the partition $u_i(t) := w_i\T(t) \psih_i(t)$ may align with distinct control inputs that work collectively to reject a disturbance.
The primary goal is to design a parameter adaptation law for $\psih(t) \in \RR^q$  such that the error $e(t)$ vanishes asymptotically. Whether this goal also achieves $\psih(t) \to \psi$ is known to depend on the excitation of the regressor. If the regressor $w(t)$ is not PE, then the requirement that $e(t)$ vanishes asymptotically can still allow for infinitely many possible steady-state values for $\psih(t)$; see \cite[Lemma~4]{MEJIA25_LCSS} for its proof.

\begin{lemma}
    \label{lem:ALB:e_and_Wpr}
    Consider $w(t) \in \RR^q$ satisfying Assumption~\ref{as:woPE_vanish} 
    and let $\cWp$ denote its non-PE subspace. Suppose $\theta \in \RR^q$. Then $w\T(t) (\theta - \psi) \to 0$ if and only if $\theta \in \psi + \cWp$.
    \dqed
\end{lemma}

This result establishes an equivalence between error regulation with a fixed parameter and the parameter belonging to an affine space $\psi + \cWp$. In turn, when regressors are not PE, additional degrees of freedom become available to steer an adaptation law to a desirable steady-state $\theta$ while still achieving error regulation. We can generalize the above for parameter estimates that evolve in a manner consistent with most adaptive laws, similar to \cite[Theorem~2.7.4]{SASTRY89}.

\begin{lemma}
    \label{lem:distWp}
    Consider $w(t) \in \RR^q$ satisfying Assumption~\ref{as:woPE_vanish} and let $\cWp$ denote its non-PE subspace.
    Suppose $\psih(t) \in \cLinf$ and $\dot{\psih}(t) \to 0$.
    Then 
    \begin{align*}
        w\T(t) (\psih(t) - \psi) \to 0
        \ &\iff \
        \dist(\psih(t) - \psi, \cWp) \to 0
        \\
        &\iff \
        M (\psih(t) - \psi) \to 0
        \,,
    \end{align*}
    where $\dist(\cdot)$ denotes the point-to-set distance and the matrix $M$ satisfies $\Ker(M) = \cWp$.
    \dqed
\end{lemma}

These observations allow us to formulate optimization problems for the selection of a suitable steady-state $\theta$ with error regulation characterized in terms of a geometric constraint that is well-suited to convex optimization 
formalisms. This paper considers a convex optimization problem with a quadratic cost. 

\begin{problem}[ALB-Q]
\label{prob:ALB-Q}
Suppose a symmetric cost matrix $Q \succeq 0$ and a nominal parameter $\psi\0 \in \RR^q$ are given.
Let $w(t) \in \RR^q$ be a regular regressor with $\cW$ its PE subspace, and suppose $w(t)$ and
$e(t)$ are available as measurements. Consider the quadratic cost function 
$J(\theta) := (\theta - \psi\0)\T Q (\theta - \psi\0)$.
Design a parameter adaptation law for $\psih(t)$ that asymptotically recovers an optimizer of
\begin{align} \label{eq:ALB:min}
        \min_{\theta}\ J(\theta)
        \quad\text{ subject to }\quad
        \theta \in \psi + \cW^{\perp} \,.
\end{align}
\end{problem}

\section{Characterization of Optimizers}
\label{sec:ALB:Q}

In this section we characterize the set of optimizers to \eqref{eq:ALB:min} for Problem~\ref{prob:ALB-Q}. First, we give a general result based on the first-order conditions for optimality. 

\begin{lemma} \label{lem:KKT}
    Let $\cW \subseteq \RR^q$ be a subspace. Consider \eqref{eq:ALB:min} where $J(\cdot)$ is convex.
    Then $\psi_{\min}$ is an optimizer if and only if $\psi_{\min} - \psi \in \cW^{\perp}$ 
    and $\nabla J(\psi_{\min}) \in \cW$.
    \dqed
\end{lemma}

Next we show that the optimizers of \eqref{eq:ALB:min} reside on an affine space depending on both the PE subspace and the cost matrix. An explicit formula is obtained by selecting a complementary subspace $\cV$ such that $\cVp$ is $Q$-orthogonal to $\cWp$.

\begin{theorem} \label{thm:ALB:Q:psd:min}
    Consider Problem~\ref{prob:ALB-Q}. Let $\cV$ be any subspace such that $\cW \oplus \cV = \RR^q$ and $Q \cWp \subseteq \cV$. Then the set of optimizers for \eqref{eq:ALB:min} is
    \begin{align} \label{eq:psim:psd}
        \psim &\in \psi\0 + \Pi_{\cVp}^{\cWp} (\psi - \psi\0) + (\cWp \cap \Ker(Q)) \,.
    \end{align}
    \dqed
\end{theorem}

When $Q \succ 0$, the only choice for $\cV$ is $\cV = Q \cWp$. Then, from \eqref{eq:psim:psd}, we have that the optimizer is unique. Figure~\ref{fig:Geo} provides a graphical interpretation of $\psim$ for the case when $\psi\0 = 0$ and $Q \succ 0$.
A question arising from Theorem~\ref{thm:ALB:Q:psd:min} is how best to choose $\cV$ to satisfy the conditions of the theorem. A natural construction is the following.

\begin{proposition} \label{prop:ALB:V:construction}
    The subspace $\cV = Q\cWp \oplus (\cWp \cap \Ker(Q))$ satisfies the conditions of Theorem~\ref{thm:ALB:Q:psd:min}.
    \dqed
\end{proposition}

The previous result shows that once $Q \succeq 0$ has been selected, it is possible to select a suitable subspace $\cV$. One may ask the converse question. Suppose a complementary subspace $\cV$ is given. Does there exist a corresponding $Q \succ 0$ such that $\cV = Q \cW^{\perp}$? The following result answers this question in the affirmative.

\begin{corollary} \label{cor:ALB:PEdecomp}
    Consider Problem~\ref{prob:ALB-Q}. Suppose $\cW \oplus \cV = \RR^q$. Then 
    \begin{align}  
        \label{eq:psim:unique}
        \psim &= \psi\0 + \Pi_{\cVp}^{\cWp} (\psi - \psi\0)
    \end{align}
    is the unique optimizer of \eqref{eq:ALB:min} for 
    $Q \succ 0$ such that 
    \begin{align} \label{cor:Qinv}
        Q\inv &= (\Pi_{\cV}^{\cW})\T (\Pi_{\cV}^{\cW}) 
               + (\Pi_{\cW}^{\cV})\T (\Pi_{\cW}^{\cV}) \,.
    \end{align}
    Moreover, we have $\cV = Q \cWp$ and $\cVp = Q\inv \cW$.
    \dqed
\end{corollary}

\section{Parameter Adaptation}
\label{sec:mumod}

Our characterization of the optimizers for Problem~\ref{prob:ALB-Q} demonstrates that we must select a subspace $\cV$ such that $\cW \oplus \cV = \RR^q$ and $Q \cW^{\perp} \subseteq \cV$. Then any optimizer has the form \eqref{eq:psim:psd}. The goal of this section is to devise an adaptive law such that $\psih(t)$ asymptotically approaches the specific optimizer 
\begin{align}
    \psim 
    &:= 
    \psi\0 + \Pi_{\cVp}^{\cWp} (\psi - \psi\0) 
    =
    \Pi_{\cVp}^{\cWp} \psi + \Pi_{\cWp}^{\cVp} \psi\0 
    \,.
    \label{eq:psim}
\end{align}
From \eqref{eq:psim} it is clear that for $\psih(t) \to \psim$ we require
\begin{subequations}
\begin{align}
    \label{eq:psim:1}
    \lim_{t \to \infty} \Pi_{\cVp}^{\cWp} \psih(t) &= \Pi_{\cVp}^{\cWp} \psi 
    \\
    \label{eq:psim:2}
    \lim_{t \to \infty} \Pi_{\cWp}^{\cVp} \psih(t) &= \Pi_{\cWp}^{\cVp} \psi\0
    \,.
\end{align}
\end{subequations}
Since $\psi\0$, unlike $\psi$, is known to us in Problem~\ref{prob:ALB-Q}, a natural approach to satisfy \eqref{eq:psim:2} is to simply append a forgetting term to a standard gradient law, resulting in
\begin{subequations}\label{eq:muMod:oblique}
\begin{align}
    \dot{\psih}
    &=
    - \gamma w(t) e - \mu \Pi_{\cWp}^{\cVp} (\psih - \psi\0)
    \\
    e
    &=
    w\T(t) \psih - d(t)
    \,,
\end{align}
\end{subequations}
mimicking the $\mu$-modification in \cite{MEJIA25_TAC}.  While this method is valid (see Theorems~\ref{thm:mumod0:oblique:GES}~and~\ref{thm:mumod0:oblique}), the estimation of the oblique projection is involved, so we propose an alternate design allowing a simpler construction, given in Section~\ref{sec:implementation}. To this end, let $M_{\cV} \succeq 0$ satisfy $\Img(M_{\cV}) = \cV$ and $\Ker(M_{\cV}) = \cVp$ (since it is symmetric). Then 
\begin{align*}
    M_{\cV} (\psih(t) - \psi\0)
    &=
    M_{\cV} \Pi_{\cWp}^{\cVp} (\psih(t) - \psi\0) \,.
\end{align*}
Thus \eqref{eq:psim:2} is equivalent to $\lim_{t \to \infty} M_{\cV} (\psih(t) - \psi\0) = 0$ (a construction for $M_{\cV}$ will be given in Section~\ref{sec:implementation}).
Therefore, the modified adaptive law is
\begin{subequations} \label{eq:ALB:Q:muMod}
\begin{align}
    \label{eq:ALB:Q:muMod:psih}
    \dot{\psih}
    &=
    - \gamma w(t) e - \mu M_{\cV} (\psih - \psi\0) \\
    \label{eq:ALB:Q:muMod:e}
    e
    &=
    w\T(t) \psih - d(t)
\end{align}
\end{subequations}
where $\gamma,\, \mu > 0$ and $M_{\cV} \succeq 0$ satisfies $\Img(M_{\cV}) = \cV$.
If this adaptation law achieves $e(t) \to 0$ and \eqref{eq:psim:2}, then \eqref{eq:psim:1} will immediately follow. This is because the conditions of Lemma~\ref{lem:distWp} are satisfied, implying $\Pi_{\cVp}^{\cWp} (\psih(t) - \psi) \to 0$. The overall correctness of \eqref{eq:ALB:Q:muMod} is shown next.

\begin{theorem} \label{thm:mumod0:GES}
    Consider system \eqref{eq:ALB:Q:muMod}.
    Suppose $w(t) \in \RR^q$ is a regular regressor and $w(t) \in \cW$.
    Let $\cV$ be any subspace such that $\cW \oplus \cV = \RR^q$ and $Q \cW^{\perp} \subseteq \cV$.
    Also, let $\psim$ be given in \eqref{eq:psim}.
    Then the equilibrium $\psih = \psim$ of \eqref{eq:ALB:Q:muMod} is GES.
    \dqed
\end{theorem}

\begin{theorem} \label{thm:mumod0}
    Consider system \eqref{eq:ALB:Q:muMod}.
    Suppose $w(t) \in \RR^q$ satisfies Assumption~\ref{as:woPE_vanish}. Let $\cV$ be any subspace such that $\cW \oplus \cV = \RR^q$ and $Q \cW^{\perp} \subseteq \cV$. Then the adaptive law \eqref{eq:ALB:Q:muMod} solves Problem~\ref{prob:ALB-Q}.
    \dqed
\end{theorem}

Similarly, one can show correctness of \eqref{eq:muMod:oblique}. Note that the proof of Theorem~\ref{thm:mumod0:oblique} is omitted because it follows the same arguments as the proof of Theorem~\ref{thm:mumod0}.

\begin{theorem} \label{thm:mumod0:oblique:GES}
    Consider system \eqref{eq:muMod:oblique}.
    Suppose $w(t) \in \RR^q$ is a regular regressor and $w(t) \in \cW$.
    Let $\cV$ be any subspace such that $\cW \oplus \cV = \RR^q$ and $Q \cW^{\perp} \subseteq \cV$.
    Also, let $\psim$ be given in \eqref{eq:psim}.
    Then the equilibrium $\psih = \psim$ of \eqref{eq:muMod:oblique} is GES.
    \dqed
\end{theorem}

\begin{theorem} \label{thm:mumod0:oblique}
    Consider system \eqref{eq:muMod:oblique}.
    Suppose $w(t) \in \RR^q$ satisfies Assumption~\ref{as:woPE_vanish}. Let $\cV$ be any subspace such that $\cW \oplus \cV = \RR^q$ and $Q \cW^{\perp} \subseteq \cV$. Then the adaptive law \eqref{eq:muMod:oblique} solves Problem~\ref{prob:ALB-Q}.
    \dqed
\end{theorem}

\section{Subspace Estimation}
\label{sec:implementation}

In this section we discuss how \eqref{eq:ALB:Q:muMod} can be implemented. Given that the subspace $\cV$ depends on the PE subspace $\cW$, it must be recovered from an online measurement of the regressor $w(t)$. 
Specifically, we must construct a matrix $M_{\cV} \succeq 0$ where $\Img(M_{\cV}) = \cV$, $\cW \oplus \cV = \RR^q$, and $Q \cWp \subseteq \cV$.
We discuss three cases, starting with $Q = I$, from which the other two cases can be extrapolated. 

\subsection{Minimum Norm Estimate}
\label{sec:implementation:I}

Suppose $Q = I$ so that $J(\theta) = \| \theta - \psi\0 \|^2$. When $\psi\0 = 0$ we are tasked with recovering $\theta$ with minimum Euclidean norm such that $e(t) \to 0$. Since $Q = I$, we have $\cV = \cWp$ and so a natural choice is $M_{\cWp} = \Pi_{\cWp}^{\cW}$.
A subspace estimator was developed in \cite{MEJIA25_TAC}, inspired by \cite{KREISSELMEIER77}, to recover this orthogonal projection.
Let $\Sigma(t) \in \RR^{q \x q}$ and consider the filter
\begin{align} \label{eq:SE:Sigma}
    \dot{\Sigma} &=
    - \veps \Sigma + \veps w(t) w\T(t)
\end{align}
with $\veps > 0$. This filter accumulates the excitation of $w(t)$ in such a way that the image of $\Sigma(t)$ spans the PE subspace of $w(t)$ in steady-state. 
The proof of this fact is based on \cite[Lemma~1]{MEJIA25_TAC}, which is itself based on \cite[Lemma~2.1]{MARINOTOMEI22}. We verified in Proposition~\ref{prop:autocorrelation} that the current notion of a PE subspace is consistent with that of \cite{MEJIA25_TAC}. Therefore, if we replace $R[w]$ (therein denoted $R_w(0)$) with $\beta\pe \Pi_{\cW}^{\cWp}$ in the proof of \cite[Lemma~1]{MEJIA25_TAC} (which we do not reproduce here), we obtain the following result.

\begin{lemma}
    \label{lem:SigmaPE}
    Suppose $w(t) \in \RR^q$ is a regular regressor.
    Let $\cW$ denote its PE subspace and let $(\beta\pe, T\pe)$ be PE constants of $w(t)$.
    Consider the filter
    \begin{align*}
            \dot{\Sigma}\pe
            &=
            - \veps \Sigma\pe + \veps (\Pi_{\cW}^{\cW^{\perp}} w)(t) (\Pi_{\cW}^{\cW^{\perp}} w)\T(t) 
    \end{align*}
    with initial condition 
    $\Sigma\pe(t_0) = \veps T\pe \beta\pe \Pi_{\cW}^{\cW^{\perp}}$.
    Then $\Sigma\pe(t)$ is symmetric, bounded, and satisfies
    \begin{align*}
        \Img(\Sigma\pe(t)) = \cW
        \,,\quad
        \Sigma\pe(t) \succeq \veps T\pe \beta\pe {\rm e}^{- \veps T\pe} \Pi_{\cW}^{\cW^{\perp}}
    \end{align*}
    for all $t \geq t_0$.
    \dqed
\end{lemma}

Notice that $\Sigma\pe(t)$ may be viewed as a steady-state of $\Sigma(t)$ since, by Assumption~\ref{as:woPE_vanish}, $\Pi_{\cW^{\perp}}^{\cW} w(t) \to 0$ and so $w(t) \to \Pi_{\cW}^{\cW^{\perp}} w(t)$. Given that the filter \eqref{eq:SE:Sigma} is asymptotically stable, $\Sigma(t) \to \Sigma\pe(t)$.
But this does not mean that our estimate $\Img(\Sigma(t))$ approaches $\Img(\Sigma\pe(t)) = \cW$. For example, if $\Sigma\pe(t) = 0$ (i.e., $\cW = \{\, 0 \,\}$) and we select an initial condition $\Sigma(t_0) \succ 0$, then we have that $\Img(\Sigma(t)) = \RR^q$ for all $t \geq t_0$ in spite of the fact that $\Sigma(t) \to \Sigma\pe(t)$. This issue is resolved in \cite[Theorem~3]{MEJIA25_TAC} by thresholding singular values to identify a subspace that is close to $\cW$.
The next result is proved in \cite[Theorem~3]{MEJIA25_TAC}, see Remark~\ref{rem:SVD}.

\begin{theorem} \label{thm:SE:Omega}
    Suppose $w(t) \in \RR^q$ is a regular regressor.
    Let $\cW$ denote its PE subspace and let $(\beta\pe,\, T\pe)$ be PE constants of $w(t)$.
    Consider $\Sigma\pe$ defined in Lemma~\ref{lem:SigmaPE}.
    Let $\sigma\tol \geq 0$ and for $S \in \RR^{q \x q}$ define the subspace
    \begin{align*}
        \cS\tol := \Img(\thresh_{\geq}(S; \sigma\tol))
        \,.
    \end{align*}
    Then for every $\sigma\tol \in (0, \veps T\pe \beta\pe {\rm e}^{- \veps T\pe})$ there exists a constant $c\tol(\veps, T\pe, \beta\pe, \sigma\tol) > 0$ such that
    \begin{align*}
        \| \Pi_{\cSp\tol}^{\cS\tol} - \Pi_{\cWp}^{\cW} \|
        \leq
        \min\{\, c\tol \| S - \Sigma\pe(t) \|, 1 \,\}
    \end{align*}
    for all $t \geq t_0$ and all $S \in \RR^{q \x q}$.
    \dqed
\end{theorem}

Altogether, we can estimate the matrix $M_{\cWp} = \Pi_{\cWp}^{\cW}$ for implementation by constructing \eqref{eq:SE:Sigma} and setting $S = \Sigma(t)$ in Theorem~\ref{thm:SE:Omega}. In the following remark we provide a few options on how one practically computes $\Pi_{\cSp\tol}^{\cS\tol}$ given $S$.
Note that the robust pseudoinverse $\pinv(\Sigma; \sigma\tol)$ performs the pseudoinverse by treating all singular values of $\Sigma$ less than $\sigma\tol$ as zero.

\begin{remark} \label{rem:SVD}
    Theorem~\ref{thm:SE:Omega} is a variant of \cite[Theorem~3]{MEJIA25_TAC}, with the minor distinction that the latter referred directly to the SVD of $S$, while here we simply write a projection $\Pi_{\cSp\tol}^{\cS\tol}$. To link the two statements, consider the SVD of $S$.
    This yields
    \begin{align}
    \label{eq:SVD}
        S
        &= 
        \begin{bmatrix} U_1 & U_2 \end{bmatrix} 
        \begin{bmatrix} \Lambda_1 & 0 \\ 0 & \Lambda_2 \end{bmatrix}
        \begin{bmatrix} V_1\T \\ V_2\T \end{bmatrix} \,,
    \end{align}
    where $\begin{bmatrix} U_1 & U_2 \end{bmatrix}$ and $\begin{bmatrix} V_1 & V_2 \end{bmatrix}$ are orthogonal matrices, and the singular values associated with $\Lambda_2$ are less than $\sigma\tol$. Then 
    \begin{align*}
        \pinv( S; \sigma\tol )
        &= 
        (\thresh_{\geq}( S; \sigma\tol))^{\dagger}
        \\
        &=
        \begin{bmatrix} V_1 & V_2 \end{bmatrix} 
        \begin{bmatrix} \Lambda_1\inv & 0 \\ 0 & 0 \end{bmatrix}
        \begin{bmatrix} U_1\T \\ U_2\T \end{bmatrix} \,.
    \end{align*}
    This yields the following equivalent formulas
    \begin{align*}
        \Pi_{\cSp\tol}^{\cS\tol}
        &=
        I - S \pinv(S; \sigma\tol)
        =
        U_2 U_2\T
        \,.
    \end{align*}
    The last formula was used in \cite[Theorem~3]{MEJIA25_TAC}; of course, either formula can be used to implement \eqref{eq:ALB:Q:muMod:psih} when $\cV = \cWp$.
    \tqed
\end{remark}

\subsection{Positive Definite Cost Matrix}
\label{sec:SE:posdef}

Next we consider $Q \succ 0$ and $\cV = Q \cWp$.
The matrix $M_{Q \cWp}$ may be easily constructed as 
\begin{align*}
    M_{Q \cWp} = Q \Pi_{\cWp}^{\cW} Q
    \,.
\end{align*}
The benefit of this choice is that we can reuse \eqref{eq:SE:Sigma}, Theorem~\ref{thm:SE:Omega}, and simply perform multiplication with $Q$, whereas constructing the oblique projection in \eqref{eq:muMod:oblique} is more involved.
To verify that $\Img(Q \Pi_{\cWp}^{\cW} Q) = Q \cWp$, let $M = Q \Pi_{\cWp}^{\cW}$ so that $\Img(M) = Q \cWp$. By symmetry and idempotence of the projection map, $M M\T = M_{Q \cWp}$. Then we use the fact that $\Img(M M\T) = \Img(M)$. 

\subsection{Positive Semi-Definite Cost Matrix}

The third case we study is when $Q \succeq 0$ is not necessarily positive definite. According to Proposition~\ref{prop:ALB:V:construction}, we can choose the complementary subspace to be $\cV = Q\cWp \oplus \cK$ with $\cK :=\cWp \cap \Ker(Q)$.
By Proposition~\ref{prop:PSD_sum} and reusing our work from Section~\ref{sec:SE:posdef}, we select
\begin{align*}
    M_{\cV}
    =
    M_{Q \cWp} + M_{\cK} 
    =
    Q \Pi_{\cWp}^{\cW} Q + \Pi_{\cK}^{\cKp}
    \,.
\end{align*}
An expression for $\Pi_{\cK}^{\cKp}$ is given next.

\begin{lemma} \label{lem:PiK}
    Suppose $w(t) \in \RR^q$ is a regular regressor.
    Let $\cW$ denote its PE subspace and let $(\beta\pe, T\pe)$ be PE constants of $w(t)$. Consider $\Sigma\pe$ defined in Lemma~\ref{lem:SigmaPE}.
    Define $\cK := \cWp \cap \Ker(Q)$.
    Then
    \begin{align*}
        \Pi_{\cK}^{\cKp}
        &=
        I - (Q + \Sigma\pe(t)) (Q + \Sigma\pe(t))^{\dagger}
        \\
        \sigma_{\min}(Q + \Sigma\pe(t))
        &\geq
        \sigma_{\min}(Q + \veps T\pe \beta\pe {\rm e}^{- \veps T\pe} \Pi_{\cW}^{\cWp})
    \end{align*}
    for all $t \geq t_0$.
    \dqed
\end{lemma}

To construct an estimate of $\Pi_{\cK}^{\cKp}$ we use the following result.

\begin{lemma} \label{lem:obliques_to_orth}
    Suppose $w(t) \in \RR^q$ is a regular regressor.
    Let $\cW$ denote its PE subspace and let $(\beta\pe, T\pe)$ be PE constants of $w(t)$. Consider $\Sigma\pe$ defined in Lemma~\ref{lem:SigmaPE}.
    Let $\vsigma\tol \geq 0$ and for $S \in \RR^{q \x q}$ define the subspace
    \begin{align*}
        \cS\tol
        :=
        \Img(\thresh_{\geq}(S; \vsigma\tol))
        \,.
    \end{align*}
    Also define $\vsigma_{\star} := \sigma_{\min}(Q + \veps T\pe \beta\pe {\rm e}^{- \veps T\pe} \Pi_{\cW}^{\cWp})$ and $\cK := \cWp \cap \Ker(Q)$.
    Then for every  $\vsigma\tol \in (0, \vsigma_{\star})$ there exists a constant $c\tol'(Q, \| \Sigma\pe \|_{\cLinf}, \vsigma_{\star}, \vsigma\tol) > 0$ such that
    \begin{align*}
        \| \Pi_{\cSp\tol}^{\cS\tol} - \Pi_{\cK}^{\cKp} \|
        &\leq
        \min\{\, c\tol' \| S - (Q + \Sigma\pe(t)) \|, 1 \,\}
    \end{align*}
    for all $t \geq t_0$ and all $S \in \RR^{q \x q}$.
    \dqed
\end{lemma}

To estimate $M_{\cK}$ for implementation we construct \eqref{eq:SE:Sigma} and then apply Lemma~\ref{lem:obliques_to_orth} with $S = Q + \Sigma(t)$.

\section{Main Result}
\label{sec:main}

Based on the findings of the previous section, a fully implementable adaptive law solving ALB-Q is
\begin{subequations} \label{eq:design}
\begin{align}
    \label{eq:design:psih}
    \dot{\psih}
    &=
    - \gamma w(t) e - \mu \Omega (\psih - \psi\0)
    \\
    e
    &=
    w\T(t) \psih - d(t)
    \\
    \dot{\Sigma}
    &=
    - \veps \Sigma + \veps w(t) w\T(t)
    \\
    \nonumber
    \Omega
    &= 
    Q (I - \Sigma \pinv( \Sigma; \sigma\tol )) Q
    \\
    \label{eq:design:Omega}
    &\quad
    + I - (Q + \Sigma )\pinv(Q + \Sigma; \vsigma\tol)
\end{align}
\end{subequations}
where $d(t) = w\T(t) \psi$, and the constants satisfy $\gamma,\, \mu,\, \veps > 0$ and $\sigma\tol,\, \vsigma\tol > 0$ are sufficiently small.
We refer to the modification of the standard gradient law in \eqref{eq:design:psih} as the $\mu$-modification. This version generalizes the $\mu$-modification from \cite{MEJIA25_TAC} as it is no longer restricted to orthogonal projections on the non-PE subspace $\cWp$. 

\begin{remark}
    Before proceeding to our main stability result, it is instructive to consider the form of $\Omega$ (assuming $\Sigma \succeq 0$) when $Q \succ 0$ and $Q = I$, the first two cases in Section~\ref{sec:implementation}. 
    If $Q \succ 0$, then $Q + \Sigma \succeq Q \succ 0$ and so
    $(Q + \Sigma) \pinv(Q + \Sigma; \vsigma\tol) = I$
    for all $\vsigma\tol < \lambda_{\min}(Q) \leq \vsigma_{\star}$. 
    Consequently, the second term in \eqref{eq:design:Omega} is zero and thus
    \begin{align*}
        \Omega &= Q (I - \Sigma \pinv( \Sigma; \sigma\tol )) Q
        \,.
    \end{align*}
    If further $Q = I$ then \eqref{eq:design:Omega} simplifies again to 
    \begin{align*}
        \Omega &= I - \Sigma \pinv( \Sigma; \sigma\tol )
        \,,
    \end{align*}
    which is the original $\mu$-modification.
    \tqed
\end{remark}

Let $M_{\cV} := Q \Pi_{\cWp}^{\cW} Q + \Pi_{\cK}^{\cKp}$ where $\cK = \cWp \cap \Ker(Q)$ and define the estimation errors $\psit := \psih - \psim$ with $\psim$ given in \eqref{eq:psim}, $\Sigt := \Sigma - \Sigma\pe(t)$ with $\Sigma\pe(t)$ given in Lemma~\ref{lem:SigmaPE}, and $\Omegat := \Omega - M_{\cV}$.
Then the closed-loop system is 
\begin{subequations}
\label{eq:cls}
\begin{align}
    \label{eq:cls:psih}
    \dot{\psit} &= - \gamma w(t) e - \mu (M_{\cV} + \Omegat) (\psit + \psim - \psi\0)
    \\
    \label{eq:e}
    e &= w\T(t) \psit  + w\T(t) (\psim - \psi)
    \\
    \label{eq:Sigt}
    \dot{\Sigt} &= - \veps \Sigt + \veps g(w(t)) \,,
\end{align}
\end{subequations}
where 
$g(w(t)) = w(t) w\T(t) - (\Pi_{\cW}^{\cW^{\perp}} w)(t) (\Pi_{\cW}^{\cW^{\perp}} w)\T(t)$.
For vector $v$ and matrix $M$ define the norm $\| (v, M) \| := \sqrt{\| v \|^2 + \| M \|_F^2}$ with $\| \cdot \|_F$ the Frobenius norm.
The following is our main result. 

\begin{theorem} \label{thm:main}
    Consider system \eqref{eq:design}.
    Suppose $w(t) \in \RR^q$ satisfies Assumption~\ref{as:woPE_vanish},
    the constants $\veps,\, \sigma\tol,\, \vsigma\tol > 0$ are selected to satisfy Theorem~\ref{thm:SE:Omega} and Lemma~\ref{lem:obliques_to_orth}, and that the resulting closed-loop system \eqref{eq:cls} admits unique solutions that are forward complete if bounded. 
    Then the adaptive law \eqref{eq:design} solves Problem~\ref{prob:ALB-Q}.
    Moreover, suppose $\eta(t)$ is a disturbance introduced additively to \eqref{eq:design:psih}; that is,
    \begin{align*}
        \dot{\psih}
        &=
        - \gamma w(t) e - \mu \Omega ( \psih - \psi\0 ) + \eta(t)
        \,.
    \end{align*}%
    Then for each $\delta > 0$ there exist $\rho_i(\delta),\, \lambda > 0$ such that
    \begin{align}
        \nonumber
        \| (\psit, \Sigt)(t) \|
        &\leq
        \rho_1 {\rm e}^{- \lambda (t - t_0)} \| (\psit, \Sigt)(t_0) \|
        \\&
        \label{eq:main}
        \quad
        + \rho_2 \int_{t_0}^{t} {\rm e}^{- \lambda (t - \tau)} \| (\Pi_{\cWp}^{\cW} w, \eta) (\tau) \| \,d\tau
    \end{align}
    for all $t \geq t_0 \geq 0$, all $(\psit, \Sigt)(t_0) \in \RR^q \x \cB(\delta)$, and all $\eta(t) \in \RR^q$.
    \dqed
\end{theorem}

\begin{remark}
    The $\mu$-modification involves SVD computations to implement the two pseudoinverses in \eqref{eq:design:Omega}. The theoretical results present these computations as being performed in continuous time, with the main motivation being the ease with which we can utilize bounds such as those in Theorem~\ref{thm:SE:Omega} and Lemma~\ref{lem:obliques_to_orth}. On the other hand, we must include a statement about existence and uniqueness of solutions and forward completeness of bounded solutions in Theorem~\ref{thm:main}, since the pseudoinverse is not a continuous operation. 
    In practice, all SVD computations would be performed in discrete-time, resulting in a hybrid design. The benefit is that one can compute the SVD less frequently, thus reducing the computational burden of subspace estimation. The present proofs can be modified to include a dwell time on the update of $\Omega$, but the theoretical statements would ultimately be the same. We have not included this extension in the present paper, see \cite{MEJIA26_TAC}. 
    \tqed
\end{remark}

\begin{remark}
    The selection of $\sigma\tol$ (and $\vsigma\tol$) depends on PE constants $(\beta\pe, T\pe)$ that are technically unknown. We provide three practical paradigms by which one can proceed with the selection of $\sigma\tol$.
    First, one can simply interpret Theorem~\ref{thm:main} as saying that for all $\sigma\tol > 0$ sufficiently small the design works as intended. Then, on a computer, the simplest choice for $\sigma\tol$ becomes numerical precision.
    
    Second, one can attempt to estimate PE constants. Suppose we have access to $w(t)$ for $t \in [t_0, t_0 + T]$ such that $w(t) \in \cW$. Since $\beta\pe > 0$ satisfies $R[w] \succeq \beta\pe I$, one has
    \begin{align*}
        \beta\pe
        \approx
        \sigma_{\min}\left(
        \frac{1}{T} \int_{t_0}^{t_0 + T} w(\tau) w\T(\tau) \,d\tau
        \right)
    \end{align*}
    for $T > 0$ sufficiently large. The right hand side provides an estimate for $\beta\pe$, while we can set $T\pe = T$.
    Alternatively, we can implement \eqref{eq:SE:Sigma} with $\Sigma(t_0) = 0$ for $t \in [t_0, t_0 + T]$. Then we can numerically find a $\sigma\tol > 0$ such that
    \begin{align*}
        \sigma\tol < \sigma_{\min}(\Sigma(t))
    \end{align*}
    for all $t$ sufficiently large. 
    In the special case of a single sinusoid, $w(t) = A \cos(\omega t + \phi)$, an easy calculation yields $\beta\pe,\, T\pe > 0$ such that
    \begin{align*}
        \beta\pe
        \leq
        0.25 A^2
        \,,\quad
        T\pe
        \geq
        2 / \omega
    \end{align*}
    are PE constants for $w(t)$.
    Another heuristic for selecting $\sigma\tol$ specific to system identification was proposed in \cite{GHADIEH26_EXT}.

    Third, one can interpret the PE constants $(\beta\pe, T\pe)$ as design parameters. That is, the designer imposes PE constants $(\beta\pe, T\pe)$ that indicate practical levels of excitation the design is expected to handle. Such levels are informed by domain-specific expertise such as bandwidth and signal power of regressors.
    Altogether, a methodology to automatically select $\sigma\tol$ is an interesting future research direction.
    \tqed
\end{remark}

We conclude with implications of Theorem~\ref{thm:main}. Of particular note is that when $w(t)$ resides in its PE subspace
(e.g., when $w(t)$ is almost periodic \cite{HALE80})
one can obtain strong stability results without requiring $w(t)$ to be PE.

\begin{corollary} \label{cor:main}
    Consider the setting of Theorem~\ref{thm:main}.
    The adaptive law \eqref{eq:design} has the following properties:
    \begin{enumerate}[label=\alph*), leftmargin=*]
        \item \label{cor:main:ES}
        if $w(t) \in \cW$ and $\eta(t) = 0$ then the equilibrium $(\psit, \Sigt) = (0, 0)$ is globally uniformly asymptotically stable and locally exponentially stable;
        \item \label{cor:main:ISS}
        if $w(t) \in \cW$ then there exist non-decreasing functions $c_i \colon \RR_{+} \to \RR_{+}$ such that
        \begin{align*}
            \| (\psit, \Sigt)(t) \|
            &\leq
            c_1(\| \Sigt(t_0) \|) {\rm e}^{- \lambda (t - t_0)} \| (\psit, \Sigt)(t_0) \|
            \\
            &\quad
            + c_2(\| \Sigt(t_0) \|) \sup_{\tau \in [t_0, t]} \| \eta(\tau) \|
        \end{align*}
        for all $t \geq t_0 \geq 0$, all $(\psit, \Sigt)(t_0) \in \RR^q \x \RR^{q \x q}$, and all $\eta(t) \in \RR^q$;
        \item \label{cor:main:vanish}
        if $(\Pi_{\cWp}^{\cW} w, \eta)(t) \to 0$ (exponentially) then $\psih(t) \to \psi_{\min}$ (exponentially).
        \dqed
    \end{enumerate}
\end{corollary}

\begin{remark}
    The underpinning of ALB is that to optimize the steady-state operation of an adaptive system, one should exploit the long-term behavior of the regressor, characterized through its PE subspace. The PE subspace as well as the PE decomposition are time-invariant quantities because they arise from the definition of PE, itself a time-invariant property. On the other hand, from a practical perspective, a regressor and its PE subspace may change abruptly, especially if the adaptive system runs continuously over long time horizons. In this case, we would expect our design to track such sudden changes. 
    This behavior has been verified in \cite[Figure~5(a)]{MEJIA25_TAC}.
    \tqed
\end{remark}

\section{Applications}
\label{sec:applications}

We present several applications of ALB where optimizing a steady-state cost on adaptive parameters provides a benefit.

\subsection{Prioritization of a Central Pattern Generator}

We begin with a pedagogical example inspired by the human motor system that regulates gait. It is known that the cerebellum is responsible for adapting the dynamics of spinal central pattern generators (CPG) \cite{MORTON06}, which provide low latency adaptive feedforward signals that drive walking. In our prior work the cerebellum was modeled as an adaptive internal model \cite{BROUCKE26}. We consider a simplified regulation problem in which an adaptive feedforward controller is prioritized over an adaptive internal model to achieve a tracking task. In so doing, we also demonstrate the extension of the ideas of the paper from static to dynamic error models.

Consider a stable scalar system
\begin{align*}
    \dot{x}
    &=
    - a x + b u
    \,,\quad
    e
    =
    x - r
\end{align*}
where $x(t) \in \RR$ is the plant state, $u(t) \in \RR$ is the control input, and $r(t) \in \RR$ is a reference.
The goal is to drive $e(t) \to 0$. Suppose $a,\, b > 0$ and let $(F, G)$ be any controllable pair with $F \in \RR^{q_r \x q_r}$ Hurwitz. Using Nikiforov's Canonical Form \cite[Lemma~2.1]{NIKBOOK22}, we model our reference using the exosystem
\begin{align*}
    \dot{w}_r
    &=
    F w_r + G r
    \,,\quad
    r
    =
    w_r\T \psi_r
\end{align*}
where $F + G \psi_r\T$ only has simple eigenvalues on the $j\omega$-axis. We construct a simplified internal model
\begin{align*}
    \dot{w}\im
    &=
    F w\im + G r
    \,,\quad
    u\im
    =
    w\im\T \psih\im
\end{align*}
where $w\im(t),\, \psih\im(t) \in \RR^q$. Define $\wt\im := w\im - w_r$.
Then the error dynamics become
\begin{align*}
    \begin{bmatrix}
        \dot{e} \\ \dot{\wt}\im
    \end{bmatrix}
    &=
    \begin{bmatrix}
        - a & b \psi\im\T
        \\
        0 & F
    \end{bmatrix}
    \begin{bmatrix}
        e \\ \wt\im
    \end{bmatrix}
    +
    \begin{bmatrix}
        b \\ 0
    \end{bmatrix}
    (u - w\im\T(t) \psi\im)
\end{align*}
for some $\psi\im \in \RR^q$. It is well known that one can design an adaptive law for $\psih\im(t)$ such that $e(t) \to 0$. 

Suppose we have access to a CPG modeled as a fixed-frequency internal model
\begin{align*}
    \dot{w}\cpg
    &=
    \begin{bmatrix}
        0 & - 2 \pi f\cpg
        \\
        2 \pi f\cpg & 0
    \end{bmatrix}
    w\cpg
    \,,\quad
    w\cpg(0)
    =
    \begin{bmatrix}
        2 \\ 0
    \end{bmatrix}
    \\
    u\cpg
    &=
    w\cpg\T \psih\cpg
\end{align*}
with frequency $f\cpg \in \RR$ and adaptive gain $\psih\cpg(t) \in \RR^2$. 
Letting $u = u\im + u\cpg$ and defining $w := (w\im, w\cpg)$, $\psih := (\psih\im, \psih\cpg)$, as well as $\psi := (\psi\im, 0)$, we arrive at the system
\begin{align*}
    \begin{bmatrix}
        \dot{e} \\ \dot{\wt}\im
    \end{bmatrix}
    &=
    \begin{bmatrix}
        - a & b \psi\im\T
        \\
        0 & F
    \end{bmatrix}
    \begin{bmatrix}
        e \\ \wt\im
    \end{bmatrix}
    +
    \begin{bmatrix}
        b \\ 0
    \end{bmatrix}
    w\T(t) (\psih - \psi)
    \,.
\end{align*}
From here it is clear that to drive $e(t) \to 0$ we must design an adaptive law for $\psih(t)$ such that $w\T(t) (\psih(t) - \psi) \to 0$; that is, we want its steady-state $\theta = (\theta\im, \theta\cpg) \in \RR^{q_r} \x \RR^2$ to satisfy $\theta \in \psi + \cWp$ where $\cWp$ is the non-PE subspace of $w(t) = (w\im, w\cpg)(t)$. To prioritize the use of the CPG we consider Problem~\ref{prob:ALB-Q} with
\begin{align} \label{eq:J:im}
    J(\theta)
    :=
    \theta\im\T Q\im \theta\im
    =
    \theta\T
    \begin{bmatrix}
        Q\im & 0
        \\
        0 & 0
    \end{bmatrix}
    \theta
\end{align}
where $Q\im \succ 0$. This cost penalizes usage of the internal model, thus favoring use of the CPG.

To make the passage from static to dynamic error models, the adaptation law remains the same, but the stability analysis requires some adjustment. In the proof of Theorem~\ref{thm:mumod0:GES} the Lyapunov functions must be updated to
\begin{align*}
    V_1(e, \wt\im, \psit)
    &:=
    e^2 + \wt\im\T P\im \wt\im + \gamma\inv b \| \psit \|^2
    \\
    V_2(t, \psit)
    &:=
    - e b w\T(t) \psit - \int_{t}^{\infty} {\rm e}^{t - \tau} (b w\T(\tau) \psit)^2 \,d\tau
\end{align*}
where $P\im \succ 0$ solves $F\T P\im + P\im F = - \kappa I$ with $\kappa > 0$ sufficiently large, similar to \cite[Lemma~2]{LORIA19_AMCA}. In the proof of Theorems~\ref{thm:mumod0}~and~\ref{thm:main}, the nominal system and the perturbation $\Delta$ must be updated to account for the error dynamics.

It is noted that, while $Q := \diag(Q\im, 0)$ is not positive definite, one can show that $\cWp \cap \Ker(Q) = \{\, 0 \,\}$. This is due to $w\cpg(t)$ being PE since $w\cpg(0) \neq 0$. This means the term $I - (Q + \Sigma) \pinv(Q + \Sigma; \vsigma\tol)$ in \eqref{eq:design:Omega} recovering the orthogonal projection on $\cWp \cap \Ker(Q)$ will eventually evaluate to $0$ and thus can be omitted. Therefore the adaptive law we implement can be simplified from \eqref{eq:design} to
\begin{align*}
    \dot{\psih}\im
    &=
    - \gamma w\im(t) e
    - \mu Q\im
    \begin{bmatrix}
        I & 0
    \end{bmatrix}
    \Omega\0
    \begin{bmatrix}
        I \\ 0
    \end{bmatrix}
    Q\im \psih\im
    \\
    \dot{\psih}\cpg
    &= - \gamma w\cpg(t) e
    \\
    \dot{\Sigma}
    &=
    - \veps \Sigma + \veps
    \begin{bmatrix}
        w\im(t) \\ w\cpg(t)
    \end{bmatrix}
    \begin{bmatrix}
        w\im\T(t) & w\cpg\T(t)
    \end{bmatrix}
    \\
    \Omega\0
    &=
    I - \Sigma \pinv(\Sigma; \sigma\tol)
    \,.
\end{align*}

\begin{figure}[t!]
    \centering
    \begin{subfigure}{.49\linewidth}
      \centering
      \includegraphics[width=\linewidth]{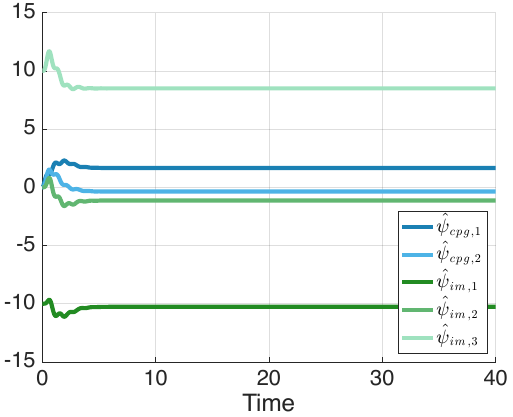}
      \caption{$(\psih\im, \psih\cpg)$ with $\mu = 0$}
      \label{fig:CPG:mu:0}
    \end{subfigure}
    \begin{subfigure}{.49\linewidth}
      \centering
      \includegraphics[width=\linewidth]{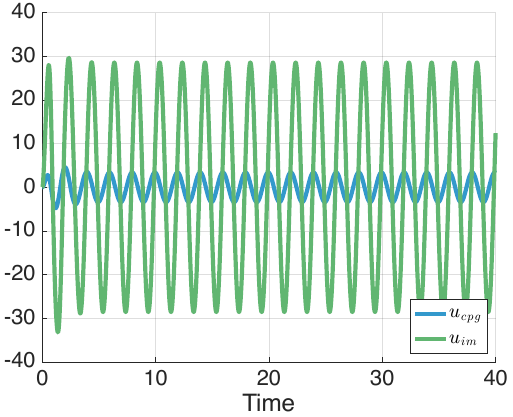}
      \caption{$(u\im, u\cpg)$ with $\mu = 0$}
      \label{fig:CPG:mu:0:u}
    \end{subfigure}
    \begin{subfigure}{.49\linewidth}
      \centering
      \includegraphics[width=\linewidth]{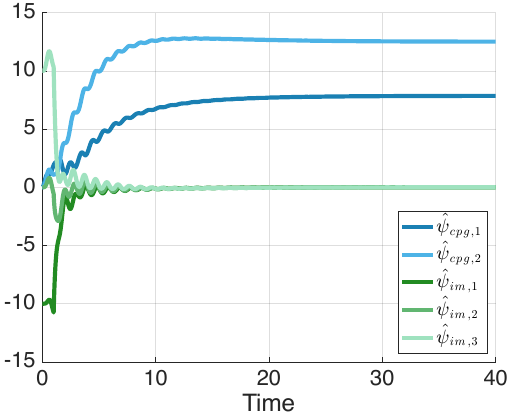}
      \caption{$(\psih\im, \psih\cpg)$ with $J = \| \theta\im \|^2$}
      \label{fig:CPG:mu:1}
    \end{subfigure}
    \begin{subfigure}{.49\linewidth}
      \centering
      \includegraphics[width=\linewidth]{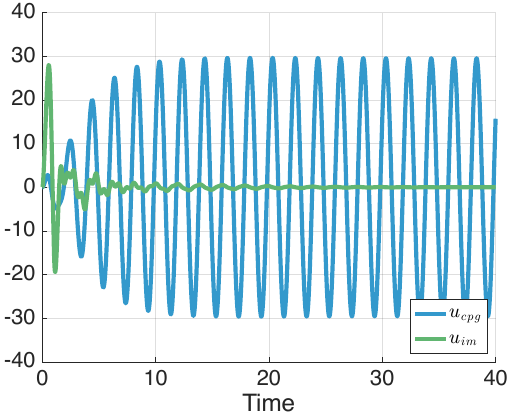}
      \caption{$(u\im, u\cpg)$ with $J = \| \theta\im \|^2$}
      \label{fig:CPG:mu:1:u}
    \end{subfigure}
    \begin{subfigure}{.49\linewidth}
      \centering
      \includegraphics[width=\linewidth]{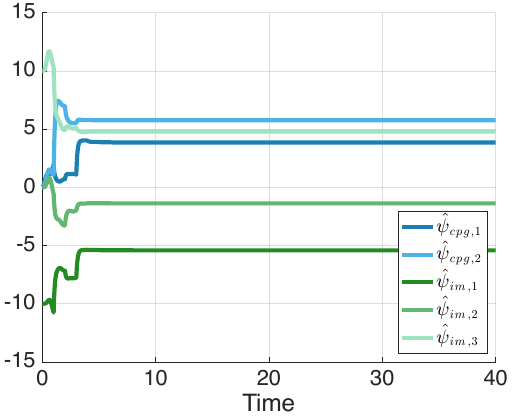}
      \caption{$(\psih\im, \psih\cpg)$ with $J = \| \theta \|^2$}
      \label{fig:CPG:mu:classic}
    \end{subfigure}
    \begin{subfigure}{.49\linewidth}
      \centering
      \includegraphics[width=\linewidth]{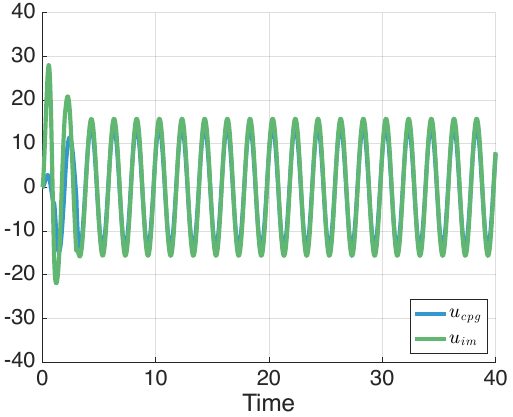}
      \caption{$(u\im, u\cpg)$ with $J = \| \theta \|^2$}
      \label{fig:CPG:mu:classic:u}
    \end{subfigure}
    \caption{Plot of $(\psih\im, u\im)$ (green) and $(\psih\cpg, u\cpg)$ (blue) without the $\mu$-modification, with the $\mu$-modification using $J(\theta) = \| \theta\im \|^2$, and with the $\mu$-modification from \cite{MEJIA25_TAC} corresponding to $J(\theta) = \| \theta \|^2$. Only by specifically penalizing $\psih\im$ with the steady-state cost \eqref{eq:J:im} can we prioritize the usage of the central pattern generator. This is seen in Figures~\ref{fig:CPG:mu:1}-\ref{fig:CPG:mu:1:u} since $u\cpg(t)$ gets larger and $u\im(t) \to 0$.}
    \label{fig:CPG:mu}
\end{figure}

For the simulations we assign parameters $a = 5$, $\mu = 10$, $b = \gamma = \veps = 1$, $\sigma\tol = 0.1$, $f\cpg = 0.5$,
\begin{align*}
    F =
    \begin{bmatrix}
        -5 & 5 & 0
        \\
        0 & -5 & 5
        \\
        0 & 0 & -5
    \end{bmatrix}
    \,,\quad
    G =
    \begin{bmatrix}
        0 \\ 0 \\ 4
    \end{bmatrix} \,.
\end{align*}
All initial conditions are zero except $w\cpg(0) = (2, 0)$ and $\psih\im(0) = (-10, 0, 10)$. The value of $\Omega\0$ is updated every $1$ time unit and held constant otherwise. 
In Figure~\ref{fig:CPG:mu} we show how the $\mu$-modification prioritizes usage of the CPG when $r(t) = 5 \sin(\pi t)$ by setting $Q\im = I$. From Figures~\ref{fig:CPG:mu:0}~and~\ref{fig:CPG:mu:0:u} we see that both the internal model and the CPG contribute to error regulation when the $\mu$-modification is turned off. When the $\mu$-modification is turned on, in Figures~\ref{fig:CPG:mu:1}~and~\ref{fig:CPG:mu:1:u}, we see that our cost function \eqref{eq:J:im} enforces $\psih\im(t) \to 0$, resulting in the output of the internal model being driven to zero. In response the CPG takes on the entire workload of tracking, as intended.
Finally, we compare with the $\mu$-modification from \cite{MEJIA25_TAC}, which corresponds to solving ALB-Q with the cost $J(\theta) = \| \theta \|^2$. The adaptive law is implemented as
\begin{align*}
    \begin{bmatrix}
        \dot{\psih}\im \\ \dot{\psih}\cpg
    \end{bmatrix}
    &=
    - \gamma
    \begin{bmatrix}
        w\im(t) \\ w\cpg(t)
    \end{bmatrix}
    e - \mu \Omega\0
    \begin{bmatrix}
        \psih\im \\ \psih\cpg
    \end{bmatrix}
\end{align*}
with the parameters given earlier.
In Figures~\ref{fig:CPG:mu:classic}~and~\ref{fig:CPG:mu:classic:u} we see that a balance between $u\im$ and $u\cpg$ is achieved. Unfortunately this balance does not prioritize the CPG.

\subsection{Prior Knowledge Retention} 

In a number of adaptive control problems, there is a benefit to keep adapted parameters as close as possible to some nominal values that capture the designer's prior knowledge or experience. First, a nominal parameter estimate $\psi\0$ may be available on a manufacturer's specification sheet, for instance, for a robot. Second, suppose we are able to collect data $\{\, (w_m, d_m)(\tau_k) \,\}_{k = 1}^{N}$ for the static error model \eqref{eq:errormodel} before implementing an adaptive law for $\psih(t)$. Here $w_m(\tau_k) = w(\tau_k) + \eta_w(\tau_k)$ and $d_m(\tau_k) = d(\tau_k) + \eta_d(\tau_k)$ are measurements of the regressor and disturbance subject to noise $(\eta_w, \eta_d)$ arising from measurement inaccuracies, hardware limitations, data corruption by adversarial actors, or capturing that the collected data is somewhat outdated (but still representative) for the current control task. A nominal parameter estimate $\psi\0$ of $\psi$ could be obtained using least-squares.

Our goal is to leverage this (known) nominal parameter $\psi\0$ in the adaptation of $\psih(t)$ by keeping $\psih(t)$ close to $\psi\0$ while maintaining that $e(t) \to 0$. This is especially important for adapted parameters that receive little excitation, since convergence of $\psih(t)$ to $\psi$ may be difficult whereas closeness to $\psi\0$ does not depend on incoming excitation.

\begin{figure}[t!]
    \centering
    \begin{subfigure}{.49\linewidth}
      \centering
      \includegraphics[width=\linewidth]{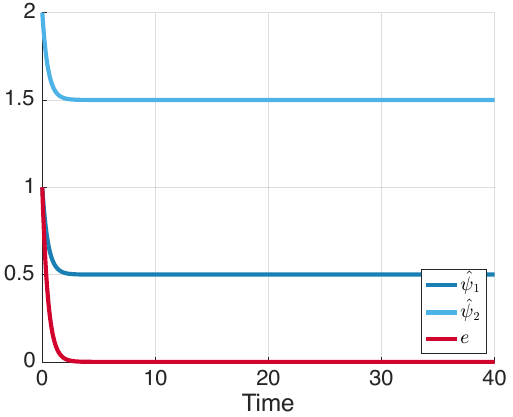}
      \caption{$Q = I$}
      \label{fig:Ret:11}
    \end{subfigure}
    \begin{subfigure}{.49\linewidth}
      \centering
      \includegraphics[width=\linewidth]{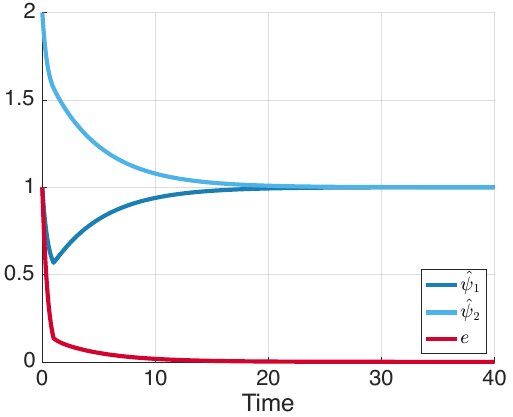}
      \caption{$Q = \diag(1, 0)$}
      \label{fig:Ret:10}
    \end{subfigure}
    \caption{Plot of $\psih$ (blue) and $e$ (red) for different cost matrices $Q$ and the nominal parameter estimate $\psi\0 = (1, 2)$. The different cost matrices reflect our degree of trust in each component of $\psi\0$. The error is always regulated to zero.
    }%
    \label{fig:Ret}
\end{figure}

To solve the prior knowledge retention problem, we can use the adaptive law \eqref{eq:design} as it minimizes the difference between the steady-state $\psih(\infty)$ and $\psi\0$ while enforcing error regulation via the constraint $\psih(\infty) \in \psi + \cWp$. In Figure~\ref{fig:Ret} we simulate \eqref{eq:design} with
\begin{align*}
    w(t) = (1, 1)
    \,,\quad
    \psi = (1, 1)
    \,,\quad
    \psi\0 = (1, 2)
    \,,
\end{align*}
$\gamma = \mu = \veps = 1$, $\sigma\tol = \vsigma\tol = 0.1$, and two different cost matrices.
All initial conditions are zero except $\psih(0) = \psi\0$. The value of $\Omega$ is updated every $1$ time unit and held constant otherwise.
For either $Q = I$ or $Q = \diag(1, 0)$ we see that $e(t) \to 0$.
The choice of $Q$ can reflect our degree of trust for certain components of $\psi\0$. Placing a higher cost on components of $\psi\0$ that we believe are trustworthy/reliable promotes their retention.
For example, by setting $Q = \diag(1, 0)$ in Figure~\ref{fig:Ret:10} we see that the first component of $\psih(t)$ recovers exactly the first component of $\psi\0 = (1, 2)$, illustrating our trust in the correctness of the first component of $\psi\0$. In contrast, $\psih_2(t)$ does not recover the second component of $\psi\0$, thus illustrating our distrust in it. Instead, since $e(t) \to 0$ and $\psih_1(t) \to 1$ imply $\psih_2(t) \to 1$, we have that $\psih(t)$ recovers the unknown parameter $\psi \neq \psi\0$.

\begin{figure}[t!]
    \centering
    \includegraphics[width=0.49\linewidth]{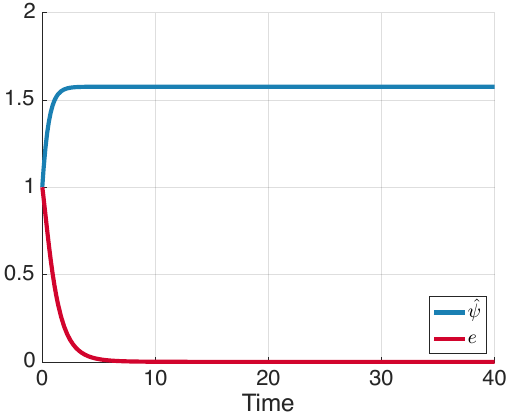}
    \caption{Plot of $\psih$ (blue) and $e$ (red) when $w(t) \to 0$ and $\psih(0) = \psi$ using the standard gradient law. Since $\psih(t) \not\to \psi$, this law does not retain knowledge of its ideal initial condition.
    }%
    \label{fig:noRet}
\end{figure}

\begin{remark}
    The reader may ask if a simpler mechanism exists to retain prior knowledge of a parameter. We work through three simple schemes, demonstrating the difficulties encountered.
    A first approach is to simply set $\psih(t) = \psi\0$ for all $t$. This approach generally fails since $e(t) \to 0$ is not guaranteed.
    A second approach is to set the initial condition $\psih(0) = \psi\0$ and then to simply implement the standard gradient law. The limitation of this approach is that it has no active mechanism to retain knowledge of $\psi\0$. 
    For example, consider the dynamic error model
    \begin{align*}
        \dot{e}
        &=
        - a e + b w\T(t) (\psih - \psi)
        \\
        \dot{\psih}
        &=
        - \gamma w(t) e
    \end{align*}
    where $a = 0.5$, $b = \gamma = \psi = 1$, $w(t) = - {\rm e}^{-t}$, and the initial conditions are set to $e(0) = 1$ and $\psih(0) = \psi$. In Figure~\ref{fig:noRet} we demonstrate that $\psih(t) \not\to \psi$ in spite of $(e, \psih) = (0, \psi)$ being an equilibrium of the closed-loop system and our ideal initialization of the adapted parameter as $\psih(0) = \psi$.
    
    A third approach is to use concurrent learning (CL) \cite{KAMALAPURKAR17,PANSHI24} with a history stack that consists solely of our collected data, resulting in the adaptive law
    \begin{align*}
        \dot{\psih}
        &=
        - \gamma w(t) e - \gamma \sum_{k = 1}^{N} w_m(\tau_k) (w_m\T(\tau_k) \psih - d_m(\tau_k))
        \,.
    \end{align*}
    Given that $\psi\0$ is computed from the collected data, the CL-based adaptive law can be viewed as a data-driven implementation of the adaptive law
    \begin{align*}
        \dot{\psih}
        &=
        - \gamma w(t) e - \gamma (\psih - \psi\0)
        \,,
    \end{align*}
    which is a $\sigma$-modification \cite{IOANNOU12}. Since the $\sigma$-modification is known to interfere with error regulation unless $\psi\0 = \psi$, one cannot guarantee $e(t) \to 0$. 
    The conclusion of these three scenarios is that a more nuanced approach is needed.
    \tqed
\end{remark}

\subsection{Balancing Performance Tradeoffs}

Consider a linear regression problem where
\begin{align*}
    d(t) &= \sin(2 \pi f(t) t) - \cos(2 \pi f(t) t)
    \\
    f(t)
    &=
    \begin{cases}
        2 & t \in [0, 66 \cdot 1) \cup [66 \cdot 2, 66 \cdot 3)
        \\
        0.5 & t \in [66 \cdot 1, 66 \cdot 2)
        \,.
    \end{cases}
\end{align*}
Because regressors are typically obtained from sensor measurements, they may be subject to imperfections.
Let $w(t) = (\sin(2 \pi f(t) t), \cos(2 \pi f(t) t))$.
We consider a scenario where one measurement of the regressor is subject to a time delay:
\begin{align*}
    w_\text{del}(t)
    =
    \begin{cases}
        w(t - 20) & t \geq 20
        \\
        0 & \text{ otherwise,}
    \end{cases}
\end{align*}
and the other measurement of the regressor is intermittent:
\begin{align*}
    w_\text{int}(t)
    =
    \begin{cases}
        0 & t \in [5k, 5k + 0.1),\, k \in \ZZ_{+}
        \\
        w(t) & \text{ otherwise.}
    \end{cases}
\end{align*}
For example, the sensor providing $w_\text{del}(t)$ may be located far away, resulting in a communication delay, whereas the measurement for $w_\text{int}(t)$ may be sent over a high-speed but faulty communication channel, resulting in dropped measurements.
Since both $w_\text{del}(t)$ and $w_\text{int}(t)$ can be used to compensate for $d(t)$, we can form the error
\begin{align*}
    e
    =
    w_\text{del}\T(t) \psih_\text{del} + w_\text{int}\T(t) \psih_\text{int} - d(t)
\end{align*}
where $\psih := (\psih_\text{del}, \psih_\text{int})$ is the adapted parameter. The adaptive control problem now becomes to improve regulation performance by balancing the impact of time delays versus intermittent measurements. To the extent possible, error regulation should still be achieved.

\begin{figure}[t!]
    \centering
    \begin{subfigure}{.49\linewidth}
      \centering
      \includegraphics[width=\linewidth]{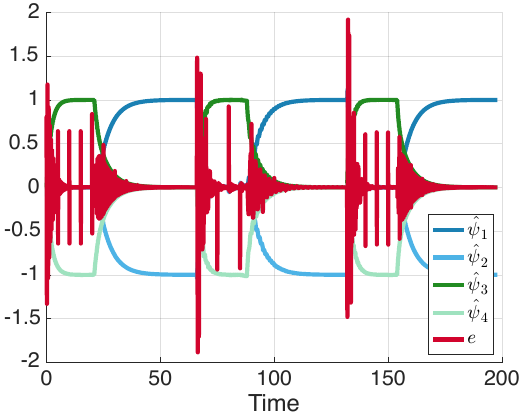}
      \caption{$Q = \diag(0, 0, 1, 1)$}
      \label{fig:TO:del}
    \end{subfigure}
    \begin{subfigure}{.49\linewidth}
      \centering
      \includegraphics[width=\linewidth]{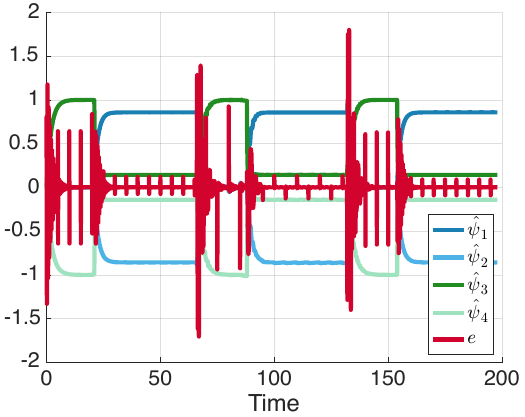}
      \caption{$Q = \diag(0.5, 0.5, 3, 3)$}
      \label{fig:TO:bal}
    \end{subfigure}
    \begin{subfigure}{.49\linewidth}
      \centering
      \includegraphics[width=\linewidth]{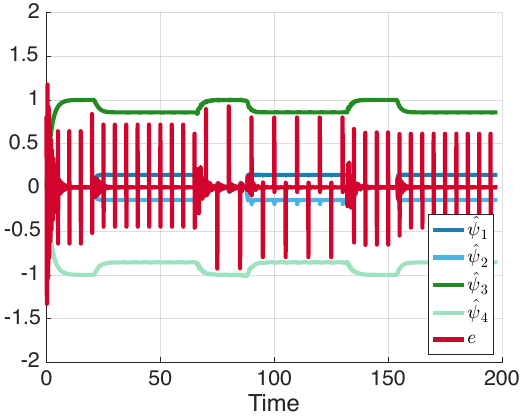}
      \caption{$Q = \diag(3, 3, 0.5, 0.5)$}
      \label{fig:TO:bal3}
    \end{subfigure}
    \begin{subfigure}{.49\linewidth}
      \centering
      \includegraphics[width=\linewidth]{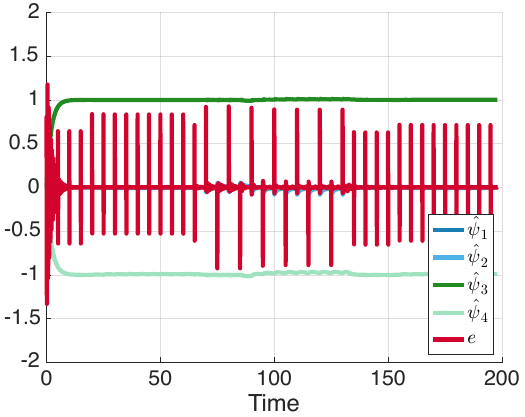}
      \caption{$Q = \diag(1, 1, 0, 0)$}
      \label{fig:TO:int}
    \end{subfigure}
    \caption{Plot of $\psih_\text{del} = (\psih_1, \psih_2)$ (blue), $\psih_\text{int} = (\psih_3, \psih_4)$ (green), and $e$ (red) for different cost matrices $Q = \diag(Q_\text{del}, Q_\text{int})$.
    In Figure~\ref{fig:TO:del}, only $\psih_\text{int}$ is penalized, resulting in an error that no longer exhibits repeated spikes after $20$ time units. Also observe that $\psih_\text{int}(t) \to 0$.
    In Figure~\ref{fig:TO:bal}, a small cost is placed on $\psih_\text{del}$, allowing small repeated spikes to appear in the error, but reducing the second transient phase envelope that occurs after $20$ time units.
    In Figure~\ref{fig:TO:bal3}, a small cost is placed on $\psih_\text{int}$, further reducing the second transient phase at the cost of larger repeated spikes in the error.
    In Figure~\ref{fig:TO:int}, only $\psih_\text{del}$ is penalized, resulting in the disappearance of transient phases due to the delayed regressor, but allowing repeated spikes due to the intermittency of $w_{\text{int}}$. Also observe that $\psih_\text{del}(t) \to 0$.}
    \label{fig:TO}
\end{figure}

ALB provides a framework to balance these tradeoffs. Consider Problem~\ref{prob:ALB-Q} with the cost matrix $Q = \diag(Q_\text{del}, Q_\text{int})$. We implement the $\mu$-modification \eqref{eq:design} with $\gamma = \mu = \veps = 1$ and $\sigma\tol = 0.1$. The value of $\Omega$ is updated every $1$ time unit and held constant otherwise.
To reduce the impact of intermittent measurements on the error, we can make $Q_\text{int}$ larger than $Q_\text{del}$ to penalize the use of large gains modulating $w_\text{int}(t)$. In doing so, in Figures~\ref{fig:TO:del}-\ref{fig:TO:bal} we see that the error exhibits smaller spikes when measurements are dropped. The tradeoff is that such behavior only manifests after 20 time units and a second transient phase occurs. The second transient phase occurs because in the first $20$ time units after $f(t)$ changes only $w_\text{int}(t)$ can be used to perform error regulation, whereas only when $w_\text{del}(t)$ becomes up to date can it gradually take on some of the error regulation load. Now, if a second transient phase is undesirable, one can make $Q_\text{del}$ larger than $Q_\text{int}$ to limit the use of the delayed regressor. As shown in Figures~\ref{fig:TO:bal3}-\ref{fig:TO:int}, the error is driven to zero faster, but it exhibits large spikes every time measurements are dropped.

\subsection{Robustness}

ALB may be used as a general tool to ensure robustness to bounded disturbances in adaptive control, regardless of whether the regressor is PE or not. Indeed, the $\mu$-modification for robust parameter adaptation in \cite{MEJIA25_TAC} corresponds to solving Problem~\ref{prob:ALB-Q} with $Q = I$.

Consider a scenario of a perturbed error measurement $e_m = e + \eta_e(t)$ where $e =  w\T(t) (\psih - \psi)$ is the usual error and $\eta_e(t) \in \RR$ is a disturbance. It is well known that there exist bounded (in fact vanishing) $w(t)$ and $\eta_e(t)$ that cause parameter drift \cite[Chapter~8.3.1]{IOANNOU12}. When using the $\mu$-modification, the disturbance $\eta_e(t)$ shows up in the adaptation dynamics as
\begin{align*}
    \dot{\psih}
    &=
    - \gamma w(t) e - \mu \Omega \psih - \gamma w(t) \eta_e(t)
    \,.
\end{align*}
Applying Theorem~\ref{thm:main} with $\eta(t) = - \gamma w(t) \eta_e(t)$ shows that parameter drift cannot occur when $\eta_e(t)$ is bounded.
The $\mu$-modification inserts a forgetting term that only affects adapted parameters that are not sufficiently excited (i.e., those that reside on the non-PE subspace $\cWp$) to ensure robustness. The excited parameters are unaffected by the forgetting term while the PE sub-regressor $w\pe(t)$ obtained from the PE decomposition of $w(t)$ ensures robust adaptation. Applying a forgetting term to excited parameters, as done in the $\sigma$-modification, would interfere with error regulation.

A second scenario regards a perturbed regressor measurement $w_m(t) = w(t) + \eta_w(t)$, resulting in an error
\begin{align*}
    e_m
    =
    w_m\T(t) \psih - w\T(t) \psi
    \,.
\end{align*}
When $\| \eta_w \|_{\cLinf}$ is sufficiently small, one can show that a bound similar to \eqref{eq:main} holds, by following similar steps to the proof of Theorem~\ref{thm:main}. When an assumption on small noise is not feasible, an alternative argument is to view $w_m(t)$ as the regressor instead of $w(t)$. If we assume the noisy regressor introduces sufficient excitation compatible with subspace estimator parameters, then we obtain the robustness result of \cite[Theorem~8]{MEJIA25_TAC}. Since larger amplitude signals generally supply more excitation, this method is not unreasonable. The adaptation dynamics become
\begin{align*}
    \dot{\psih}
    &=
    - \gamma w_m(t) e' - \mu \Omega \psih - \gamma w_m(t) \eta_w\T(t) \psi
    \\
    e'
    &=
    w_m\T(t) (\psih - \psi) \,,
\end{align*}
so we can reuse Theorem~\ref{thm:main} to deduce robustness.

\section{Proofs}
\label{sec:proofs}

\begin{proof}[Proof of Proposition~\ref{prop:LA:Q_comp}]

\begin{itemize} 
\item[a)] 
First, we show $\cV \cap Q \cVp = \{\, 0 \,\}$. 
Let $v \in \cV \cap Q \cVp$. Then there exists $v_2 \in \cVp$ such that $v = Q v_2 \in \cV$. Computing $v_2\T Q v_2 = v_2\T v = 0$ we obtain that $v_2 \in \Ker(Q)$. But then $v = Q v_2 = 0$ and so it must be that $\cV \cap Q \cVp = \{\, 0 \,\}$.
Second, we show $\cV + (Q \cV)^{\perp} = \RR^q$.
By Proposition~\ref{prop:LA:perp_sum} this is equivalent to showing that $\cVp \cap Q \cV = \{ 0 \}$. However, this is immediate based on the above argument (by swapping the roles of $\cV$ and $\cVp$). 

\item[b)] 
Follows immediately from the definition of $Q$-orthogonal. 

\item[c)] 
Let $\cU$ be any subspace such that $((Q \cV)^{\perp} \cap \cV) \oplus \cU = (Q \cV)^{\perp}$. Then because $((Q \cV)^{\perp} \cap \cV) \subseteq \cV$ we have
\begin{align*}
        \cV + \cU 
        = 
        (\cV + ((Q \cV)^{\perp} \cap \cV)) + \cU 
        =
        \cV + (Q \cV)^{\perp}
        =
        \RR^q
        \,.
\end{align*}
To show independence, notice by definition of $\cU$, $\cU \subseteq (Q \cV)^{\perp}$ and
$ (\cV \cap (Q \cV)^{\perp}) \cap \cU = \{ 0 \}$. Thus,
\begin{align*}
    \cV \cap \cU 
    =
    (\cV \cap \cU) \cap (Q \cV)^{\perp} 
    =
    (\cV \cap (Q \cV)^{\perp}) \cap \cU 
    =
    \{\, 0 \,\} \,.
\end{align*}

\item[d)] 
Fix $v \in \cVp$. Note $Q \cUp \subseteq \cV$ implies $\cVp \subseteq (Q \cUp)^{\perp}$. Therefore, for all $u \in \cUp$ we have $0 = v\T (Q u)$. By symmetry of $Q$ we have $0 = (Q v)\T u$ for all $u \in \cUp$, meaning $Q v \in (\cUp)^{\perp} = \cU$. Since $v \in \cVp$ was arbitrary, we conclude $Q \cVp \subseteq \cU$.

\item[e)] 
Finally, suppose $Q \succ 0$, so that $Q$ has a symmetric positive definite square root $Q^{\frac{1}{2}}$. Then $Q\inv \succ 0$, because for any $v \neq 0$, $v\T Q\inv v = \| Q^{-\frac{1}{2}} v \|^2 > 0$. Let $u \in (Q \cV)^{\perp}$. Then $u\T Q v = 0$ for all $v \in \cV$, which implies $Q u = Q\T u \in \cVp$, or $u \in Q\inv \cV^{\perp}$. By reversing the above logic, we obtain $(Q \cV)^{\perp} = Q\inv \cV^{\perp}$. Using a), we get
$\cV + Q\inv \cV^{\perp} = \cV + (Q \cV)^{\perp} = \RR^q$ and $\cV \cap Q\inv \cVp = \{ 0 \}$.
\end{itemize}
\end{proof}

\begin{proof}[Proof of Proposition~\ref{prop:LA:projPair:props}]

\begin{itemize}
\item[a)] 
By \ref{itm:proj:P1}-\ref{itm:proj:P2} we have $D_{\cV_i} U_{\cV_i} = 0$. In conjunction with \ref{itm:proj:P3} we obtain
\begin{align*}
        \begin{bmatrix}
            D_{\cV_2} \\ D_{\cV_1}
        \end{bmatrix}
        \begin{bmatrix}
            U_{\cV_1} & U_{\cV_2}
        \end{bmatrix}
        =
        \begin{bmatrix}
            I & 0 \\ 0 & I
        \end{bmatrix}
        =
        I
\end{align*}
as desired.

\item[b)] 
By \ref{prop:LA:projPair:props:inv} we have
    \begin{align*}
        I =
        \begin{bmatrix}
            U_{\cV_1} & U_{\cV_2}
        \end{bmatrix}
        \begin{bmatrix}
            D_{\cV_2} \\ D_{\cV_1}
        \end{bmatrix}
        =
        U_{\cV_1} D_{\cV_2} + U_{\cV_2} D_{\cV_1}
        \,.
    \end{align*}
Then for any $v \in \RR^q$ we obtain $0 = v - v = (\Pi_{\cV_1}^{\cV_2} - U_{\cV_1} D_{\cV_2}) v + (\Pi_{\cV_2}^{\cV_1} - U_{\cV_2} D_{\cV_1}) v$ where $(\Pi_{\cV_1}^{\cV_2} - U_{\cV_1} D_{\cV_2}) v \in \cV_1$ and $(\Pi_{\cV_2}^{\cV_1} - U_{\cV_2} D_{\cV_1}) v \in \cV_2$ by \ref{itm:proj:P1}.
Since $\cV_1 \oplus \cV_2 = \RR^q$, by linear independence we have $(\Pi_{\cV_1}^{\cV_2} - U_{\cV_1} D_{\cV_2}) v = 0$. Given that this holds for all $v \in \RR^q$, we conclude $\Pi_{\cV_1}^{\cV_2} = U_{\cV_1} D_{\cV_2}$.

\item[c)] 
Observe that \ref{itm:proj:P1}-\ref{itm:proj:P2} for the pair $(U_{\cV_2^{\perp}}, D_{\cV_1^{\perp}}) := (D_{\cV_2}\T, U_{\cV_1}\T)$ are satisfied since%
    \begin{align*}
        \Img(D_{\cV_2}\T) 
        &= 
        \Ker(D_{\cV_2})^{\perp} = \cV_2^{\perp} \\
        \Ker(D_{\cV_2}\T)
        &=
        \Img(D_{\cV_2})^{\perp} = (\RR^{q - \dim(\cV_2)})^{\perp} = \{\, 0 \,\}
        \\
        \Img(U_{\cV_1}\T) 
        &= 
        \Ker(U_{\cV_1})^{\perp} = \{\, 0 \,\}^{\perp} = \RR^{q - \dim(\cV_1^{\perp})} \\
        \Ker(U_{\cV_1}\T)
        &=
        \Img(U_{\cV_1})^{\perp} = \cV_1^{\perp}
    \end{align*}
by the fundamental theorem of linear algebra and \ref{itm:proj:P1}-\ref{itm:proj:P2} for the projection pair $(U_{\cV_1}, D_{\cV_2})$.
Finally, \ref{itm:proj:P3} follows from the fact that $I = I\T = (D_{\cV_2} U_{\cV_1})\T = U_{\cV_1}\T D_{\cV_2}\T$.
\end{itemize}
\end{proof}

\begin{proof}[Proof of Proposition~\ref{prop:PSD_sum}]
    \\
    We first consider the kernel relation. 
    The inclusion $\Ker(M_1 + M_2) \supseteq \Ker(M_1) \cap \Ker(M_2)$ is immediate. For the converse statement, let $v \in \Ker(M_1 + M_2)$. Since $M_i$ are positive semi-definite, we have
    \begin{align*}
        0
        =
        v\T (M_1 + M_2) v
        &=
        v\T M_1 v + v\T M_2 v
        \geq
        v\T M_i v
        \geq
        0
    \end{align*}
    where $i \in \{\, 1, 2 \,\}$. Thus $v\T M_i v = 0$, or equivalently $v \in \Ker(M_i)$ for each $i \in \{\, 1, 2 \,\}$ by positive semi-definiteness. Thus, $v \in \Ker(M_1) \cap \Ker(M_2)$.
    For the statement about the images, note that $\Ker(M)^{\perp} = \Img(M\T)$.
    By Proposition~\ref{prop:LA:perp_sum}, 
    $\Img((M_1 + M_2)\T) = \Img(M_1\T) + \Img(M_2\T)$.
    The result follows by symmetry of the $M_i$.
\end{proof}

\begin{proof}[Proof of Lemma~\ref{lem:thresh}]
    \\
    Let $\sigma_i(M)$ denote the $i$-th largest singular value of $M \in \RR^{q_1 \x q_2}$ and define $\thresh_{<}(M; \vsigma)$ synonymously to $\thresh_{\geq}(M; \vsigma)$ but this time only keeping singular values less than $\vsigma$.
    Then
    \begin{align*}
        \| \thresh_{\geq}(A + \Delta; \vsigma) - A \|
        &=
        \| \Delta - \thresh_{<}(A + \Delta; \vsigma) \|
        \\
        &\leq
        \| \Delta \| + \| \thresh_{<}(A + \Delta; \vsigma) \|
        \,.
    \end{align*}
    Now let $r := \rank(A)$. To deal with the $\thresh_{<}(\cdot)$ term we require Weyl's Theorem \cite[Theorem~1]{STEWART98}, stating that
    \begin{align*}
        | \sigma_r(A + \Delta) - \sigma_r(A) |
        &\leq
        \| \Delta \|
        \\
        | \sigma_{r + 1}(A + \Delta) - \sigma_{r + 1}(A) |
        &\leq
        \| \Delta \|
        \,.
    \end{align*}
    If $A$ is full rank then we use the convention $\sigma_{r + 1}(A) = 0$ and $\sigma_{r + 1}(A + \Delta) = 0$ to avoid explicitly dealing with this vacuous case.
    Using the reverse triangle inequality and that fact that $\sigma_r(A) = \sigma_{\min}(A)$ we have $\sigma_r(A + \Delta) \geq \sigma_{\min}(A) - \| \Delta \|$. Additionally, since $r = \rank(A)$ we have that $\sigma_{r + 1}(A) = 0$, this yields $\sigma_{r + 1}(A + \Delta) \leq \| \Delta \|$.
    Define $\sigma_{\star}(\vsigma) := \min\{\, \vsigma, \sigma_{\min}(A) - \vsigma \,\}$, which is strictly positive when $\vsigma \in (0, \sigma_{\min}(A))$.
    We consider two cases.

    {\em Case~1:}
    Suppose $\| \Delta \| < \sigma_{\star}(\vsigma)$. Then 
    \begin{align*}
        \sigma_r(A + \Delta)
        \geq
        \sigma_{\min}(A) - \| \Delta \|
        >
        \vsigma 
        > \| \Delta \|
        \geq
        \sigma_{r + 1}(A + \Delta)
        \,.
    \end{align*}
    This implies that $\| \thresh_{<}(A + \Delta; \vsigma) \| = \sigma_{r + 1}(A + \Delta) \leq \| \Delta \|$ and so
    $\| \thresh_{\geq}(A + \Delta; \vsigma) - A \| \leq 2 \| \Delta \|$.

    {\em Case~2:}
    Suppose that $\| \Delta \| \geq \sigma_{\star}(\vsigma)$. Since $\| \thresh_{<}(A + \Delta; \vsigma) \| \leq \vsigma$, we have that
    \begin{align*}
        \| \thresh_{\geq}(A + \Delta; \vsigma) - A \|
        \leq
        \| \Delta \| + \frac{\vsigma}{\sigma_{\star}(\vsigma)} \| \Delta \|
        =:
        c(\vsigma) \| \Delta \|
        \,.
    \end{align*}

    The result then follows since $c(\vsigma) \geq 2$ by the fact that $\sigma_{\star}(\vsigma) \leq \vsigma$.
\end{proof}

\begin{proof}[Proof of Proposition~\ref{prop:Vaux}]
    \\
    Define the shorthand $e(t, \psit) := w\T(t) \psit$.
    Observe that
    \begin{align*}
        | V\aux(t, \psit) |
        &=
        \int_{t}^{\infty} {\rm e}^{t - \tau} (w\T(\tau) \psit)^2 \,d\tau
        \\
        &\leq
        \int_{t}^{\infty} {\rm e}^{t - \tau} \| w \|_{\cLinf}^2 \| \psit \|^2 \,d\tau
        =
        \| w \|_{\cLinf}^2 \| \psit \|^2
        \,,
    \end{align*}
    so we focus on its Lie derivative computation. Using the fact that $w(t)$ is bounded, we can apply Leibniz's integral rule followed by the Cauchy-Schwarz inequality to obtain
    \begin{align*}
        \dot{V}\aux(t, \psit)
        &=
        - 0 + e^2(t, \psit)
        \\
        &\quad
        - \int_{t}^{\infty} {\rm e}^{t - \tau} e^2(\tau, \psit) + 2 {\rm e}^{t - \tau} e(\tau, \psit) w\T(\tau) \dot{\psit} \,d\tau
        \\
        &\leq
        V\aux(t, \psit) + e^2(t, \psit)
        \\
        &\quad
        + \int_{t}^{\infty} {\rm e}^{t - \tau} \cdot 2 | e(\tau, \psit) | \, \| w \|_{\cLinf} \| \dot{\psit} \| \,d\tau
        \,.
    \end{align*}
    Since $2 a b \leq 0.5 a^2 + 2 b^2$ (by the Peter-Paul inequality) we have that $\dot{V}\aux(t, \psit)$ is upper bounded by
    \begin{align*}
        0.5 V\aux(t, \psit) + e^2(t, \psit) + \int_{t}^{\infty} {\rm e}^{t - \tau} \cdot 2 \| w \|_{\cLinf}^2 \| \dot{\psit} \|^2 \,d\tau
        \,,
    \end{align*}
    where we used $a = | e(\tau, \psit) |$ and $b = \| w \|_{\cLinf} \| \dot{\psit} \|$. The result then follows by evaluating the integral.
\end{proof}

\begin{proof}[Proof of Proposition~\ref{prop:Vaux:PE}]
    \\
    Define $s_k := t + k T\pe$.
    Then 
    \begin{align*}
        \int_{t}^{\infty} {\rm e}^{t - \tau} (w\T(\tau) \psit)^2 \,d\tau
        &=
        \sum_{k = 0}^{\infty} \int_{s_k}^{s_{k + 1}} {\rm e}^{t - \tau} (w\T(\tau) \psit)^2 \,d\tau
        \\
        &\geq
        \sum_{k = 0}^{\infty} \int_{s_k}^{s_{k + 1}} {\rm e}^{t - s_{k+1}} (w\T(\tau) \psit)^2 \,d\tau
        \\
        &=
        \sum_{k = 0}^{\infty} {\rm e}^{- (k + 1) T\pe} \int_{s_k}^{s_{k + 1}} (w\T(\tau) \psit)^2 \,d\tau
        \,.
    \end{align*}
    Next, since $s_{k + 1} = s_k + T\pe$ we can apply the PE inequality \eqref{eq:PE} to the integral term.
    Recall that the limit of a geometric series with ratio $r \in (-1, 1)$ is $(1 - r)\inv$. Therefore
    \begin{align*}
        \int_{t}^{\infty} {\rm e}^{t - \tau} (w\T(\tau) \psit)^2 \,d\tau
        &\geq
        \sum_{k = 0}^{\infty} {\rm e}^{- (k + 1) T\pe} T\pe \beta\pe \| \psit \|^2
        \\
        &=
        \sum_{k = 0}^{\infty} ({\rm e}^{- T\pe})^k {\rm e}^{- T\pe} T\pe \beta\pe \| \psit \|^2
        \\
        &=
        (1 - {\rm e}^{- T\pe})\inv {\rm e}^{- T\pe} T\pe \beta\pe \| \psit \|^2
        \,.
    \end{align*}
    Then $(1 - {\rm e}^{- T\pe})\inv {\rm e}^{- T\pe} = ({\rm e}^{T\pe} - 1)\inv$ proves the result.
\end{proof}

\begin{proof}[Proof of Proposition~\ref{prop:autocorrelation}]
    \\
    Fix $\al \in \RR^q$ and consider $\al\T w(t) \in \RR$. By \cite[Proposition~2.7.1]{SASTRY89}, the scalar signal $\al\T w(t)$ is not PE (i.e., $\al \in \cW^{\star}$) if and only if $R[\al\T w] = 0$. Noting that $0 = R[\al\T w] = \al\T R[w] \al$, we get $\al \in \cW^{\star}$ if and only if $\al \in \Ker(R[w])$, as desired.
    By symmetry of $R[w]$,  $\cW = \Ker(R[w])^{\perp} = \Img(R[w])$. 
\end{proof}

\begin{proof}[Proof of Lemma~\ref{lem:distWp}]
    \\
    Let $W$ and $W\pr$ be insertion maps with orthonormal columns for $\cW$ and $\cWp$.
    First, recall that
    \begin{align}
        \label{eq:distWp}
        \dist(\al, \cWp)
        :=
        \inf_{v \in \cWp} \| \al - v \|
        =
        \| \Pi_{\cW}^{\cWp} \al \|
        =
        \| W\T \al \|
        \,.
    \end{align}
    We begin by proving
    \begin{align*}
        w\T(t) (\psih(t) - \psi)\T \to 0
        \ \iff \
        \dist(\psih(t) - \psi, \cWp) \to 0
        \,.
    \end{align*}
    Define $e(t) := w\T(t) (\psih(t) - \psi)$.
    Using the PE decomposition $w(t) = W w\pe(t) + W\pr w\pr(t)$ we have
    \begin{align*}
        e(t)
        &=
        w\pe\T(t) W\T (\psih(t) - \psi) 
        + w\pr\T(t) W\pr\T (\psih(t) - \psi)
        \,.
    \end{align*}
    Since $\psih(t) \in \cLinf$ and $w\pr(t) \to 0$, we see that $e(t) \to 0$ if and only if $w\pe\T(t) W\T (\psih(t) - \psi) \to 0$.
    By \eqref{eq:distWp}, it is immediate that $\dist(\psih(t) - \psi, \cWp) \to 0$ implies $e(t) \to 0$, so we only prove the reverse direction. 

    Suppose $e(t) \to 0$.
    Define $\al(t) := W\T (\psih(t) - \psi)$. Then by our work above we have that $w\pe\T(t) \al(t) \to 0$. Notice that $\dot{\psih}(t) \to 0$ implies $\dot{\al}(t) \to 0$.
    Let $(\beta\pe,\, T\pe)$ be PE constants for $w(t)$. 
    Then
    \begin{align*}
        \lim_{t \to \infty} \int_{t}^{t + T\pe} (\al\T(\tau) w\pe(\tau))^2 \,d\tau
        =
        0
        \,.
    \end{align*}
    One can show that $(a + b)^2 \geq 0.5 a^2 - 2 b^2$ for all $a,\, b \in \RR$. This yields
    \begin{align*}
        G\pe(t) 
        &:=
        \int_{t}^{t + T\pe} (\al\T(\tau) w\pe(\tau))^2 \,d\tau
        \\&
        =
        \int_{t}^{t + T\pe} ((\al(t) + \al(\tau) - \al(t))\T w\pe(\tau))^2 \,d\tau
        \\&
        \geq
        0.5 \int_{t}^{t + T\pe} (\al\T(t) w\pe(\tau))^2 \,d\tau
        \\&
        \quad -
        2\int_{t}^{t + T\pe} ((\al(\tau) - \al(t))\T w\pe(\tau))^2 \,d\tau
        \\&
        \geq
        0.5 \beta\pe T\pe \| \al(t) \|^2
        \\&
        \quad-
        2 \int_{t}^{t + T\pe} \left( \sup_{s \geq t} \| \dot{\al}(s) \| \right)^2 (\tau - t)^2 \| w\pe \|_{\cLinf}^2 \,d\tau
        \\&
        \geq
        0.5 \beta\pe T\pe \| \al(t) \|^2
        - 2 T\pe^3 \| w\pe \|_{\cLinf}^2 \left( \sup_{s \geq t} \| \dot{\al}(s) \| \right)^2
    \end{align*}
    where we have used the PE property of $w\pe(t)$ and the vector-valued Mean Value Theorem \cite[p.~116]{RUDIN76} in the first inequality followed by the fact that $| \tau - t | \leq T\pe$ in the final inequality.
    Since $G\pe(t) \to 0$, $\dot{\al}(t) \to 0$, and $w\pe(t) = W\T w(t) \in \cLinf$ we can take the limit of the above to conclude that $\al(t) \to 0$.
    Since $\| \al(t) \| = \dist(\psih(t) - \psi, \cWp)$, by \eqref{eq:distWp}, this proves the first if and only if statement.

    Next we prove that
    \begin{align*}
        \dist(\psih(t) - \psi, \cWp) \to 0
        \ \iff \
        M (\psih(t) - \psi) \to 0
        \,.
    \end{align*}
    Using \eqref{eq:distWp}, we see that $\dist(\al, \cWp) = \| \Pi_{\cW}^{\cWp} \al \|$ and $\| M \al \|$ are both norms on $\cW$. Since $\cW$ is finite dimensional, by equivalence of norms there exist $c_1,\, c_2 > 0$ such that
    \begin{align*}
        c_1 \dist(\al, \cWp)
        \leq
        \| M \al \|
        \leq
        c_2 \dist(\al, \cWp)
    \end{align*}
    for all $\al \in \cW$. Now let $\al = \al_1 + \al_2 \in \RR^q$ with $\al_1 \in \cW$ and $\al_2 \in \cWp$. Then the above inequalities still hold since $\dist(\al, \cWp) = \dist(\al_1, \cWp)$ and $\| M \al \| = \| M \al_1 \|$. Thus we may substitute $\al = \psih(t) - \psi$ to prove the result.
\end{proof}

\begin{proof}[Proof of Lemma~\ref{lem:KKT}]
\\
Let $W$ be a matrix having orthonormal columns such that $\cW = \Img(W)$. Then $\theta \in \psi + \cW^{\perp}$ if and only if $W\T (\theta - \psi) = 0$.
Define the Lagrangian $\cL(\theta, \nu) := J(\theta) + \nu\T W\T (\theta - \psi)$.
By the Karush-Kuhn-Tucker (KKT) conditions \cite[Proposition~5.3.3]{BERTSEKAS09} we have that $\psi_{\min}$ is an optimizer of \eqref{eq:ALB:min} if and only if
\begin{subequations}
    \begin{align}
        \label{eq:KKT:1st}
        0 &= \nabla_{\psih} \cL(\psi_{\min}, \nu) = \nabla J(\psi_{\min}) + W \nu
        \quad\text{for some } \nu
        \\
        \label{eq:KKT:primal}
        0 &= W\T (\psi_{\min} - \psi)
        \,.
    \end{align}
\end{subequations}
Notice that \eqref{eq:KKT:1st} is equivalent to $\nabla J(\psi_{\min}) \in \cW$ and \eqref{eq:KKT:primal} is equivalent to $\psi_{\min} - \psi \in \cW^{\perp}$.
\end{proof}

\begin{proof}[Proof of Theorem~\ref{thm:ALB:Q:psd:min}]
\\
Since $J(\theta) = (\theta - \psi\0)\T Q (\theta - \psi\0)$ we have $\nabla J(\theta) = 2 Q (\theta - \psi\0)$.
By Lemma~\ref{lem:KKT}, we want to show $\psim - \psi \in \cWp$ and $Q (\psim - \psi\0) \in \cW$ if and only if \eqref{eq:psim:psd}.

($\implies$)
Suppose $\psim - \psi \in \cWp$ and $Q (\psim - \psi\0) \in \cW$. First, since $\Pi_{\cVp}^{\cWp} (\psim - \psi) = 0$ we have
\begin{align}
    \label{eq:opt:Vp}
    \Pi_{\cVp}^{\cWp} (\psim - \psi\0)
    =
    \Pi_{\cVp}^{\cWp} (\psi - \psi\0)
    \,.
\end{align}
Second, we have
$Q (\psim - \psi\0) = Q \Pi_{\cWp}^{\cVp} (\psim - \psi\0) + Q \Pi_{\cVp}^{\cWp} (\psim - \psi\0)$.
By Proposition~\ref{prop:LA:Q_comp}.\ref{prop:LA:Q_comp:contain2}, $Q \cWp \subseteq \cV$ implies $Q \cVp \subseteq \cW$. Therefore $Q \Pi_{\cVp}^{\cWp} (\psim - \psi\0) \in \cW$ and $Q (\psim - \psi\0) \in \cW$, so it must be that $Q \Pi_{\cWp}^{\cVp} (\psim - \psi\0) \in \cW \cap Q \cWp$.
By Proposition~\ref{prop:LA:Q_comp}.\ref{prop:LA:Q_indep:independent} we have $\cW \cap Q \cWp = \{\, 0 \,\}$, resulting in $0 = Q \Pi_{\cWp}^{\cVp} (\psim - \psi\0)$; that is,
\begin{align} \label{eq:opt:QWp}
    \Pi_{\cWp}^{\cVp} (\psim - \psi\0) \in \Ker(Q) \cap \cWp
    \,.
\end{align}
Combining \eqref{eq:opt:Vp} and \eqref{eq:opt:QWp} we have
\begin{align*}
    \psim - \psi\0
    &=
    \Pi_{\cVp}^{\cWp} (\psim - \psi\0) + \Pi_{\cWp}^{\cVp} (\psim - \psi\0)
    \\
    &\in
     \Pi_{\cVp}^{\cWp} (\psi - \psi\0) + \Ker(Q) \cap \cWp
     \,.
\end{align*}

($\impliedby$)
Suppose \eqref{eq:psim:psd} holds. Then
\begin{align*}
    \psim - \psi
    &\in
    \psi\0 - \psi + \Pi_{\cVp}^{\cWp} (\psi - \psi\0) + (\cWp \cap \Ker(Q))
    \\
    &=
    - \Pi_{\cWp}^{\cVp} (\psi - \psi\0) + (\cWp \cap \Ker(Q))
    \subseteq
    \cWp
    \,.
\end{align*}
Next, by Proposition~\ref{prop:LA:Q_comp}.\ref{prop:LA:Q_comp:contain2} we have
\begin{align*}
    Q (\psim - \psi\0)
    &\in
    Q \Pi_{\cVp}^{\cWp} (\psi - \psi\0) + Q (\cWp \cap \Ker(Q))
    \\
    &=
    \{\, Q \Pi_{\cVp}^{\cWp} (\psi - \psi\0) \,\}
    \subseteq Q \cVp \subseteq \cW
    \,,
\end{align*}
as desired.
\end{proof}

\begin{proof}[Proof of Proposition~\ref{prop:ALB:V:construction}]
\\
Clearly $Q \cW^{\perp} \subseteq \cV$ and so we just need to show that $\cW \oplus \cV = \RR^q$. First, it is obvious that 
$\cW \cap (\cW^{\perp} \cap \Ker(Q))= \{\, 0 \,\}$. 
Second, by Proposition~\ref{prop:LA:Q_comp}, 
$\cW \cap Q \cWp = \{\, 0 \,\}$. 
Third, since $\Ker(Q) = \Img(Q)^{\perp}$, 
$Q \cWp \cap (\cW^{\perp} \cap \Ker(Q)) = \{\, 0 \,\}$.
It remains to show that the direct sum of these subspaces spans $\RR^q$. Suppose not. Then $\cW \oplus Q \cW^{\perp} \oplus (\cW^{\perp} \cap \Ker(Q)) \subsetneq \RR^q$. By the Rank-Nullity Theorem 
\begin{align*}
    q
    &=
    \dim(\RR^q) \\
    &>
    \dim(\cW) + \dim(Q \cW^{\perp}) + \dim(\cW^{\perp} \cap \Ker(Q)) \\
    &=
    \dim(\cW) + \dim(\cW^{\perp})
    =
    q
    \,,
\end{align*}
which is a contradiction.
\end{proof}

\begin{proof}[Proof of Corollary~\ref{cor:ALB:PEdecomp}]
\\
By Theorem~\ref{thm:ALB:Q:psd:min} we know that if $Q \succ 0$ is given, then the unique optimizer of \eqref{eq:ALB:min} is
\begin{align*}
    \psi_{\star}
    &=
    \psi\0 + \Pi_{(Q \cWp)^{\perp}}^{\cWp} (\psi - \psi\0)
    \,.
\end{align*}
Comparing the latter expression with \eqref{eq:psim:unique}, we see that the result is obtained if we can select $Q \succ 0$ such that $\cV = Q \cWp$. Consider $Q\inv$ given in \eqref{cor:Qinv}. First we show $Q\inv \succ 0$. Let $v = v_1 + v_2 \in \cW \oplus \cV = \RR^q$. Then $v\T Q\inv v = \| v_1 \|^2 + \| v_2 \|^2 > 0$ for all $v \neq 0$, as required.
Second we show $\cV = Q \cWp$, or equivalently $\cV = (Q\inv \cW)^{\perp}$. 
Observe that $\cW \oplus (Q\inv \cW)^{\perp} = \RR^q$ by applying Proposition~\ref{prop:LA:Q_comp}.\ref{prop:LA:Q_comp:Qpd} followed by Proposition~\ref{prop:LA:perp_sum}.
Given that $\cW \oplus \cV = \RR^q$, it suffices to show  $\cV \subseteq (Q\inv \cW)^{\perp}$.
So fix $v \in \cV$ and let $w \in \cW$ be arbitrary, then we have
\begin{align*}
    v\T Q\inv w 
    &= v\T \left[ (\Pi_{\cV}^{\cW})\T (\Pi_{\cV}^{\cW}) 
     + (\Pi_{\cW}^{\cV})\T (\Pi_{\cW}^{\cV}) \right] w \\
    &=  (\Pi_{\cV}^{\cW} v)\T (\Pi_{\cV}^{\cW} w ) 
     +  (\Pi_{\cW}^{\cV} v )\T (\Pi_{\cW}^{\cV} w )  \\
    &= v\T 0 + 0\T w = 0 
    \,,
\end{align*}
thus proving the result.
\end{proof}

\begin{proof}[Proof of Theorem~\ref{thm:mumod0:GES}]
    \\
    Define $\psit := \psih - \psim$.
    Using $\Img(\Pi_{\cVp}^{\cWp}) = \cVp = \Ker(M_{\cV})$ and \eqref{eq:psim} we have 
    \begin{align*}
        (\Pi_{\cW}^{\cV})\T \psim
        &=
        \Pi_{\cVp}^{\cWp} \psim
        =
        \Pi_{\cVp}^{\cWp} \psi
        =
        (\Pi_{\cW}^{\cV})\T \psi
        \\
        M_{\cV} \psim 
        &= 
        M_{\cV} ( \psi\0 + \Pi_{\cVp}^{\cWp} (\psi - \psi\0) )
        =
        M_{\cV} \psi\0 \,.
    \end{align*}
    Additionally, since $w(t) \in \cW$, $w(t) = \Pi_{\cW}^{\cV} w(t)$. Then the error may be expressed as
    \begin{align*}
        e
        =
        w\T(t) (\psih - \psi)
        &=
        w\T (t) (\Pi_{\cW}^{\cV})\T (\psih - \psi)
        \\
        &=
        w\T (t) (\Pi_{\cW}^{\cV})\T (\psih - \psim)
        =
        w\T(t) \psit
        \,.
    \end{align*}
    Also $M_{\cV} (\psih - \psi\0) = M_{\cV} (\psih - \psim) = M_{\cV} \psit$.
    Altogether, the closed-loop system becomes
    \begin{align*}
        \dot{\psit}
        &=
        - \gamma w(t) e - \mu M_{\cV} \psit
        \,,\quad
        e
        =
        w\T(t) \psit
    \end{align*}
    and we want to show that its origin is GES.

    Consider the projection pairs
    \begin{align} \label{eq:projPair}
        \Pi_{\cW}^{\cV}
        &=
        U_{\cW} D_{\cV}
        \,,\quad
        \Pi_{\cV}^{\cW}
        =
        U_{\cV} D_{\cW}
    \end{align}
    where $U_{\cV}$ satisfies $M_{\cV} = U_{\cV} U_{\cV}\T$. Such an insertion map $U_{\cV}$ can always be constructed by computing the compact SVD $M_{\cV} = U \Lambda U\T$ and setting $U_{\cV} = U \Lambda^{1/2}$.
    Define the coordinate transformations
    \begin{align} \label{eq:transform}
        \begin{bmatrix}
            \psit\pe \\ \psit\pr
        \end{bmatrix}
        :=
        \begin{bmatrix}
            U_{\cW}\T \\ U_{\cV}\T
        \end{bmatrix} \psit
        \,,\quad
        \begin{bmatrix}
            w\pe \\ w\pr
        \end{bmatrix}
        :=
        \begin{bmatrix}
            D_{\cV} \\ D_{\cW}
        \end{bmatrix} w
    \end{align}
    and observe that
    \begin{align*}
        e
        &=
        w\T(t) \psit
        =
        w\T(t) (\Pi_{\cW}^{\cV})\T \psit
        =
        w\pe\T(t) \psit\pe
    \end{align*}
    since $w(t) \in \cW$.
    We begin with the classic Lyapunov function $V_1(\psit) := \gamma\inv \| \psit \|^2$. A direct computation yields the Lie derivative
    \begin{align*}
        \dot{V}_1(\psit)
        &=
        - 2 (w\pe\T(t) \psit\pe)^2
        - 2 \gamma\inv \mu \| \psit\pr \|^2
        \,.
    \end{align*}
    Next consider the auxiliary function
    \begin{align*}
        V_2(t, \psit)
        &:=
        - \int_{t}^{\infty} {\rm e}^{t - \tau} (w\T(\tau) \psit)^2 \,d\tau
        \,.
    \end{align*}
    By Proposition~\ref{prop:Vaux} we have that
    \begin{align*}
        \dot{V}_2(t, \psit)
        &\leq
        0.5 V_2(t, \psit) + (w\T(t) \psit)^2 + 2 \| w \|_{\cLinf}^2 \| \dot{\psit} \|^2
        \,.
    \end{align*}
    Since $w\T(t) \psit = w\pe\T(t) \psit\pe$ and $w\pe(t)$ is PE by the PE decomposition of $w(t)$, we can apply Proposition~\ref{prop:Vaux:PE} to conclude there exists $c\pe > 0$ such that
    \begin{align*}
        \dot{V}_2(t, \psit)
        &\leq
        - \frac{c\pe}{2} \| \psit\pe \|^2 + (w\pe\T(t) \psit\pe)^2 + 2 \| w \|_{\cLinf}^2 \| \dot{\psit} \|^2
        \,.
    \end{align*}
    Using $(a + b)^2 \leq 2 a^2 + 2 b^2$ we have that
    \begin{align*}
        \| \dot{\psit} \|^2
        \leq
        2 \gamma^2 \| w \|_{\cLinf}^2 (w\pe\T(t) \psit\pe)^2
        + 2 \mu^2 \| U_{\cV} \|^2 \| \psit\pr \|^2
        \,.
    \end{align*}
    Combining the above two facts we arrive at
    \begin{align*}
        \dot{V}_2(t, \psit)
        &\leq
        - \frac{c\pe}{2} \| \psit\pe \|^2
        + \gamma_e (w\pe\T(t) \psit\pe)^2
        + \gamma\pr \| \psit\pr \|^2
    \end{align*}
    where $\gamma_e := 1 + 4 \gamma^2 \| w \|_{\cLinf}^4$ and $\gamma\pr := 4 \mu^2 \| U_{\cV} \|^2 \| w \|_{\cLinf}^2$.

    Finally, consider $V(t, \psit) := V_1(\psit) + \varrho V_2(t, \psit)$ where $\varrho > 0$ is to be selected sufficiently small.
    Observe that $V(t, \psit)$ is quadratic for all $\varrho > 0$ sufficiently small since
    \begin{align*}
        (\gamma\inv - \varrho \| w \|_{\cLinf}^2) \| \psit \|^2
        \leq
        V(t, \psit)
        \leq
        \gamma\inv \| \psit \|^2
    \end{align*}
    by Proposition~\ref{prop:Vaux} and the fact that $V_2(t, \psit) \leq 0$. In particular, $c_1(\varrho) := \gamma\inv - \varrho \| w \|_{\cLinf}^2 > 0$ for all $\varrho \in (0, (\gamma \| w \|_{\cLinf}^2)\inv)$. Computing its Lie derivative we find
    \begin{align*}
        \dot{V}(t, \psit)
        &\leq
        - 0.5 \varrho c\pe \| \psit\pe \|^2
        - (2 \gamma\inv \mu - \varrho \gamma\pr) \| \psit\pr \|^2
        \\
        &\quad
        - (2 - \varrho \gamma_e) (w\pe\T(t) \psit\pe)^2
        \\
        &\leq
        - c_3(\varrho) \| \psit \|^2
    \end{align*}
    for some $c_3(\varrho) > 0$ for all $\varrho > 0$ sufficiently small.
    Then $\psit = 0$ is GES by \cite[Theorem~4.10]{KHALIL02}.
\end{proof}

\begin{proof}[Proof of Theorem~\ref{thm:mumod0}]
\\
Define $\psit := \psih - \psim$ and $w\0(t) := \Pi_{\cW}^{\cV} w(t)$. By \cite[Lemma~3]{MEJIA25_LCSS} the PE subspace of $w\0(t)$ is $\Pi_{\cW}^{\cV} \cW = \cW$.
From the proof of Theorem~\ref{thm:mumod0:GES} recall that $w\0\T(t) (\psih - \psi) = w\0\T(t) \psit$ and $M_{\cV} (\psih - \psi\0) = M_{\cV} \psit$. Therefore
\begin{align*}
    e
    &=
    w\T(t) (\psih - \psi)
    \\
    &=
    w\0\T(t) (\psih - \psi) + (\Pi_{\cV}^{\cW} w)\T(t) (\psih - \psi)
    \\
    &=
    w\0\T(t) \psit
    + (\Pi_{\cV}^{\cW} w)\T(t) \psit
    + (\Pi_{\cV}^{\cW} w)\T(t) (\psim - \psi)
\end{align*}
and so we can rewrite \eqref{eq:ALB:Q:muMod} as
\begin{subequations} \label{eq:mumod0:cls}
\begin{align}
    \dot{\psit}
    &=
    - \gamma w\0(t) e\0 - \mu M_{\cV} \psit + \Delta(t, \psit)
    \\
    e\0
    &=
    w\0\T(t) \psit
\end{align}
\end{subequations}
where $e = e\0 + \Delta_e(t, \psit)$ and
\begin{align*}
    \Delta(t, \psit)
    &:=
     - \gamma \Pi_{\cV}^{\cW} w(t) e
    - \gamma w\0(t) \Delta_e(t, \psit)
    \\
    \Delta_e(t, \psit)
    &:=
    (\Pi_{\cV}^{\cW} w)\T(t) \psit + (\Pi_{\cV}^{\cW} w)\T(t) (\psim - \psi)
    \,.
\end{align*}
Let us refer to the system \eqref{eq:mumod0:cls} with $\Delta(t, \psit) = 0$ as the {\em nominal system}. By Theorem~\ref{thm:mumod0:GES} we have that the equilibrium $\psit = 0$ of the nominal system is GES.
In particular, since $w\0(t) = \Pi_{\cW}^{\cV} w(t)$ is bounded by Assumption~\ref{as:woPE_vanish} and the nominal system is linear time-varying, the nominal system admits a global quadratic Lyapunov function by the converse Theorem \cite[Theorem~4.12]{KHALIL02}.

Now we return to the perturbed system \eqref{eq:mumod0:cls}. 
Since $\Pi_{\cV}^{\cW} w(t) \to 0$ by the PE decomposition of $w(t)$, it is easily shown that
$\| \Delta(t, \psit) \| \leq \delta_1(t) \| \psit \| + \delta_2(t)$
for some $\delta_i(t) \to 0$. As such, we can apply \cite[Lemma~9.6]{KHALIL02} to conclude $\psit(t) \to 0$. In turn, $\psih(t) \to \psi_{\min}$, thus solving Problem~\ref{prob:ALB-Q}.
\end{proof}

\begin{proof}[Proof~of~Theorem~\ref{thm:mumod0:oblique:GES}]
    \\
    Define $\psit := \psih - \psim$. By the same arguments as in the proof of Theorem~\ref{thm:mumod0:GES}, we have that \eqref{eq:muMod:oblique} becomes
    \begin{align*}
        \dot{\psit}
        &=
        - \gamma w(t) e - \mu \Pi_{\cWp}^{\cVp} \psit
        \,,\quad
        e
        =
        w\T(t) \psit
        \,.
    \end{align*}
    By Proposition~\ref{prop:LA:projPair:props}.\ref{prop:LA:projPair:props:transpose}, recall that $\Pi_{\cWp}^{\cVp} = D_{\cW}\T U_{\cV}\T$.
    Applying the coordinate transformation \eqref{eq:transform} and noting that $w\pr(t) = 0$ because $w(t) \in \cW$, we have that
    \begin{alignat*}{2}
        \dot{\psit}\pe
        &=
        - (\gamma U_{\cW}\T U_{\cW}) w\pe(t) e
        \\
        \dot{\psit}\pr
        &=
        - \mu \psit\pr &&- (\gamma U_{\cV}\T U_{\cW}) w\pe(t) e
    \end{alignat*}
    where $e = w\pe\T(t) \psit\pe$. Note that $\gamma U_{\cW}\T U_{\cW} \succ 0$ and $w\pe(t)$ is PE. Therefore, the equilibrium $\psit\pe = 0$ is GES by \cite[Theorem~2.16]{NARENDRA89}. Since $\mu > 0$, we have a linear cascade interconnection of GES systems. In turn, the equilibrium $(\psit\pe, \psit\pr) = (0, 0)$ is GES. Undoing the coordinate transformation proves the result.
\end{proof}

\begin{proof}[Proof of Lemma~\ref{lem:PiK}]
    \\
    It suffices to show that $\Pi_{\cKp}^{\cK} = (Q + \Sigma\pe(t)) (Q + \Sigma\pe(t))^{\dagger}$. By \cite[Eq.~(3.88)]{YANAI11} we must show $\Img(Q + \Sigma\pe(t)) = \cKp$ for all $t \geq t_0$. Since $Q,\, \Sigma\pe(t) \succeq 0$, by Proposition~\ref{prop:PSD_sum}, Lemma~\ref{lem:SigmaPE}, and Proposition~\ref{prop:LA:perp_sum}, we have that
    \begin{align*}
        \Img(Q + \Sigma\pe(t))
        &=
        \Img(Q) + \Img(\Sigma\pe(t))
        \\
        &=
        \Img(Q) + \cW
        \\
        &=
        (\Img(Q)^{\perp} \cap \cWp)^{\perp}
        \\
        &=
        (\Ker(Q) \cap \cWp)^{\perp}
        =
        \cKp
    \end{align*}
    for all $t \geq t_0$.

    To bound $\sigma_{\min}(Q + \Sigma\pe(t))$, define $\beta\0 := \veps T\pe \beta\pe {\rm e}^{- \veps T\pe} > 0$ and note that $\cKp = \Img(Q + \beta\0 \Pi_{\cW}^{\cWp})$ by similar argument to before.
    Since all matrices involved are symmetric positive semi-definite, consider the compact SVDs
    \begin{align*}
        Q + \Sigma\pe(t) &= U_1(t) \Lambda_1(t) U_1\T(t)
        \,,\quad
        Q + \beta\0 \Pi_{\cW}^{\cWp} = U_2 \Lambda_2 U_2\T
    \end{align*}
    where $\lambda_{\min}(\Lambda_1(t)) = \sigma_{\min}(Q + \Sigma\pe(t))$ and $\lambda_{\min}(\Lambda_2) = \sigma_{\min}(Q + \beta\0 \Pi_{\cW}^{\cWp})$. By Lemma~\ref{lem:SigmaPE} we have that $Q + \Sigma\pe(t) \succeq Q + \beta\0 \Pi_{\cW}^{\cWp}$, implying
    \begin{align*}
        \Lambda_1(t)
        &=
        U_1\T(t) (Q + \Sigma\pe(t)) U_1(t)
        \\
        &\succeq
        U_1\T(t) (Q + \beta\0 \Pi_{\cW}^{\cWp}) U_1(t)
        \\
        &=
        U_1\T(t) U_2 \Lambda_2 U_2\T U_1(t)
        \\
        &\succeq
        \lambda_{\min}(\Lambda_2) U_1\T(t) U_2 U_2\T U_1(t)
        \,.
    \end{align*}
    Observe that $\Img(U_1(t)) = \cKp = \Img(U_2)$ and $U_2 U_2\T = \Pi_{\cKp}^{\cK}$ imply $U_2 U_2\T U_1(t) = U_1(t)$. Combined with $U_1\T(t) U_1(t) = I$, we have 
    $\Lambda_1(t) \succeq \lambda_{\min}(\Lambda_2) I$; that is, $\lambda_{\min}(\Lambda_1(t)) \geq \lambda_{\min}(\Lambda_2)$ for all $t \geq t_0$.
\end{proof}

\begin{proof}[Proof of Lemma~\ref{lem:obliques_to_orth}]
    \\
    Since $\Pi_{\cSp\tol}^{\cS\tol} = I - S \pinv(S; \vsigma\tol)$ and by Lemma~\ref{lem:PiK}, we have
    \begin{align*}
        \Pi_{\cSp\tol}^{\cS\tol} - \Pi_{\cK}^{\cKp}
        &=
        (Q + \Sigma\pe(t)) (Q + \Sigma\pe(t))^{\dagger} - S \pinv(S; \vsigma\tol)
        \\
        &=
        (Q + \Sigma\pe(t)) ( (Q + \Sigma\pe(t))^{\dagger} - \pinv(S; \vsigma\tol))
        \\
        &\quad
        +( (Q + \Sigma\pe(t)) - S ) \pinv(S; \vsigma\tol)
    \end{align*}
    where we added and subtracted $(Q + \Sigma\pe(t)) \pinv(S; \vsigma\tol)$ in the final equality. 

    We collect a few facts about $\pinv(S; \vsigma\tol)$. By construction we have that $\pinv(S; \vsigma\tol) = (\thresh_{\geq}(S; \vsigma\tol))^{\dagger}$. Since $\sigma_{\min}(\thresh_{\geq}(S; \vsigma\tol)) \geq \vsigma\tol$, we have that  $\| \pinv(S; \vsigma\tol) \| \leq \vsigma\tol\inv$.
    As such, we have 
    \begin{align*}
        \| &\Pi_{\cSp\tol}^{\cS\tol} - \Pi_{\cK}^{\cKp} \|
        \\
        &\leq
        (\lambda_{\max}(Q) + \| \Sigma\pe \|_{\cLinf}) \| (Q + \Sigma\pe(t))^{\dagger} - \pinv(S; \vsigma\tol) \|
        \\
        &\quad
        + \vsigma\tol\inv \| (Q + \Sigma\pe(t)) - S \|
        \,.
    \end{align*}
    We focus on the first term. 
    Using $\sigma_{\min}(Q + \Sigma\pe(t)) \geq \vsigma_{\star}$ (see Lemma~\ref{lem:PiK}) and the lower bound on $\sigma_{\min}(\thresh_{\geq}(S; \vsigma\tol))$, we can apply \cite[Ch.~3, Thrm.~3.8]{STEWART90} to obtain
    \begin{align*}
        \| &(Q + \Sigma\pe(t))^{\dagger} - \pinv(S; \vsigma\tol) \|
        \\
        &\leq
        \phi \max\{\, \vsigma_{\star}^{-2}, \vsigma\tol^{-2} \,\}
        \| (Q + \Sigma\pe(t)) - \thresh_{\geq}(S; \vsigma\tol) \|
    \end{align*}
    with $\phi = (1 + \sqrt{5}) / 2$ the golden ratio.
    Given that $\vsigma\tol \in (0, \vsigma_{\star})$ we have the simplification $\max\{\, \vsigma_{\star}^{-2}, \vsigma\tol^{-2} \,\} = \vsigma\tol^{-2}$.
    Using the facts $\vsigma_{\star} \leq \sigma_{\min}(Q + \Sigma\pe(t))$ and $\vsigma\tol \in (0, \vsigma_{\star})$, we now apply Lemma~\ref{lem:thresh} to deduce
    \begin{align*}
        \| &(Q + \Sigma\pe(t)) - \thresh_{\geq}(S; \vsigma\tol) \|
        \\
        &\leq
        \left(
        1 + \frac{\vsigma\tol}{\min\{\, \vsigma\tol, \vsigma_{\star} - \vsigma\tol \,\}}
        \right)
        \| (Q + \Sigma\pe(t)) - S \|
        \,.
    \end{align*}
    Combining the above inequalities gives us the expression for $c\tol'(Q, \| \Sigma\pe \|_{\cLinf}, \vsigma_{\star}, \vsigma\tol)$. The inclusion of the $\min\{\, \cdot, 1 \,\}$ follows from the fact that the induced $2$-norm of the difference of orthogonal projections is no greater than $1$.
\end{proof}

\begin{proof}[Proof of Theorem~\ref{thm:main}]
    \\
    Define $w\0(t) := \Pi_{\cW}^{\cV} w(t)$.
    Then, by following a similar procedure to the proof of Theorem~\ref{thm:mumod0}, the closed-loop $\psit$ dynamics \eqref{eq:cls:psih} become
    \begin{align*}
        \dot{\psit}
        &=
        - \gamma w\0(t) e\0 - \mu M_{\cV} \psit + \Delta(t, \psit, \Sigt) + \eta(t)
        \\
        e\0
        &=
        w\0\T(t) \psit
    \end{align*}
    where
    \begin{align*}
        \Delta(t, \psit, \Sigt)
        &:=
        - \gamma \Pi_{\cV}^{\cW} w(t) e
        - \gamma w\0(t) \Delta_e(t, \psit)
        \\&
        \quad
        - \mu \Omegat (\psit + (\psim - \psi\0))
        \\
        \Delta_e(t, \psit)
        &:=
        (\Pi_{\cV}^{\cW} w)\T(t) \psit + (\Pi_{\cV}^{\cW} w)\T(t) (\psim - \psi)
        \,.
    \end{align*}
    Note that the current definition of $\Delta(\cdot)$ includes a new $\Omegat$ term due to the use of the subspace estimator.
    As shown in the proof of Theorem~\ref{thm:mumod0}, when $(\Delta, \eta) = 0$ we have that the equilibrium $\psit = 0$ is GES and it admits a global quadratic Lyapunov function.
    
    To obtain a convolution bound on $\psit(t)$, our goal is to apply \cite[Lemma~9.4]{KHALIL02}.
    To do this we must obtain suitable bounds on $\Delta(\cdot)$.
    First, since $\Pi_{\cV}^{\cW} = \Pi_{\cV}^{\cW} \Pi_{\cWp}^{\cW}$ we have that $\| \Pi_{\cV}^{\cW} w(t) \| \leq \| \Pi_{\cV}^{\cW} \| \| \Pi_{\cWp}^{\cW} w(t) \|$.
    Next, by Theorem~\ref{thm:SE:Omega} and Lemma~\ref{lem:obliques_to_orth} there exists a $\bar{c} > 0$ such that $\| \Omegat \| \leq \bar{c} \| \Sigt \| \leq \bar{c} \| \Sigt \|_F$.
    Therefore, one can show that
    \begin{align*}
        \| \Delta(t, \psit, \Sigt(t)) \|
        &\leq
        b_1 \| (\Pi_{\cWp}^{\cW} w, \Sigt)(t) \| \| \psit \| 
        \\&
        \quad
        + b_2 \| (\Pi_{\cWp}^{\cW} w, \Sigt)(t) \|
    \end{align*}
    for some constants $b_1,\, b_2 \geq 0$.
    Additionally, we have that
    \begin{align*}
        \| g(w(t)) \|
        &\leq
        (2 \| w \|_{\cLinf} + \| \Pi_{\cWp}^{\cW} w(t) \|) \| \Pi_{\cWp}^{\cW} w(t) \|
        \\
        &\leq
        3 \| w \|_{\cLinf} \| \Pi_{\cWp}^{\cW} w(t) \|
    \end{align*}
    which shows $g(w(t)) \to 0$ since $\Pi_{\cWp}^{\cW} w(t) \to 0$ by the PE decomposition. In turn, $\Sigt(t) \to 0$ and so we conclude that \cite[Eq.~(9.20)]{KHALIL02} holds (see \cite[Lemma~9.5]{KHALIL02}) but with the associated constant $\eta$ (not the disturbance $\eta(t)$) depending on $\delta$ due to the fact that $\Sigt(t)$ depends on $\Sigt(t_0) \in \cB(\delta)$.
    As such, we can now apply \cite[Lemma~9.4]{KHALIL02} with respect to the perturbation $\Delta(t, \psit, \Sigt(t)) + \eta(t)$ to obtain that there exist constants $\rho_{1i}(\delta),\, \lambda_1 > 0$ such that
    \begin{align*}
        \| \psit(t) \|
        &\leq
        \rho_{11} {\rm e}^{- \lambda_1 (t - t_0)} \| \psit(t_0) \|
        \\&
        \quad
        + \rho_{12} \int_{t_0}^{t} {\rm e}^{- \lambda_1 (t - \tau)} \| (\Pi_{\cWp}^{\cW} w, \Sigt, \eta) (\tau) \| \,d\tau
    \end{align*}
    for all $t \geq t_0 \geq 0$, all $(\psit, \Sigt)(t_0) \in \RR^q \x \cB(\delta)$, and all $\eta(t) \in \RR^q$.

    Next, we compute a convolution bound on $\Sigt(t)$. By explicitly solving \eqref{eq:Sigt} we obtain
    \begin{align*}
        \| \Sigt(t) \|_F
        &\leq
        {\rm e}^{- \veps (t - t_0)} \| \Sigt(t_0) \|_F
        + \veps \int_{t_0}^{t} {\rm e}^{- \veps (t - \tau)} \| g(w(\tau)) \|_F \,d\tau
    \end{align*}
    for all $t \geq t_0 \geq 0$ and all $\Sigt(t_0) \in \RR^{q \x q}$. Note that also $\| g(w(\tau)) \|_F \leq 3 \| w \|_{\cLinf} \| \Pi_{\cWp}^{\cW} w(\tau) \|$. Therefore, by combining our convolution bounds for $\psit(t)$ and $\Sigt(t)$, one can show that \eqref{eq:main} holds.

    Finally, to show that Problem~\ref{prob:ALB-Q} is solved, suppose $\eta(t) = 0$; that is, there is no disturbance. Since $\Pi_{\cWp}^{\cW} w(t) \to 0$ as argued earlier, \eqref{eq:main} implies $\psit(t) \to 0$. Since $\psit = \psih - \psim$, this proves the result.
\end{proof}

\begin{proof}[Proof~of~Corollary~\ref{cor:main}]
\begin{itemize}
\item[a)] 
If $w(t) \in \cW$ then $\Pi_{\cWp}^{\cW} w(t) = 0$. Since $\eta(t) = 0$ by assumption, the convolution bound (18) simplifies to
\begin{align*}
    \| (\psit, \Sigt)(t) \|
    \leq
    \rho_1 {\rm e}^{- \lambda (t - t_0)} \| (\psit, \Sigt)(t_0) \|
\end{align*}
for all $\delta > 0$, all $t \geq t_0 \geq 0$, and all $(\psit, \Sigt)(t_0) \in \RR^q \x \cB(\delta)$. In other words, we have exponential stability over $\RR^q \x \cB(\delta)$ for every $\delta > 0$. By \cite[Proposition~1]{MEJIA23_ARC} this is equivalent to global uniform asymptotic stability and local exponential stability.

\item[b)] 
If $w(t) \in \cW$ then $\Pi_{\cWp}^{\cW} w(t) = 0$. Hence (18) becomes
\begin{align*}
    &\| (\psit, \Sigt)(t) \|
    \\
    &\leq
    \rho_1 {\rm e}^{- \lambda (t - t_0)} \| (\psit, \Sigt)(t_0) \|
    + \rho_2 \int_{t_0}^{t} {\rm e}^{- \lambda (t - \tau)} \| \eta(\tau) \| \,d\tau
    \\
    &\leq
    \rho_1 {\rm e}^{- \lambda (t - t_0)} \| (\psit, \Sigt)(t_0) \|
    + \frac{\rho_2}{\lambda} \cdot \sup_{\tau \in [t_0, t]} \| \eta(\tau) \|
\end{align*}
for all $\delta > 0$, all $t \geq t_0 \geq 0$, all $(\psit, \Sigt)(t_0) \in \RR^q \x \cB(\delta)$, and all $\eta(t) \in \RR^q$.
Since the $\rho_i(\delta)$ depend on $\delta$, the radius of the ball bounding $\Sigt(t_0)$, there exist non-decreasing functions $c_i \colon \RR_{+} \to \RR_{+}$ such that
\begin{align*}
    \| (\psit, \Sigt)(t) \|
    &\leq
    c_1(\| \Sigt(t_0) \|) {\rm e}^{- \lambda (t - t_0)} \| (\psit, \Sigt)(t_0) \|
    \\
    &\quad
    + c_2(\| \Sigt(t_0) \|) \sup_{\tau \in [t_0, t]} \| \eta(\tau) \|
\end{align*}
for all $t \geq t_0 \geq 0$, all $(\psit, \Sigt)(t_0) \in \RR^q \x \RR^{q \x q}$, and all $\eta(t) \in \RR^q$.

\item[c)] 
Note that we can rewrite (18) as
\begin{align*}
     \| (\psit, \Sigt)(t) \|
    &\leq
    \rho_1 {\rm e}^{- \lambda (t - t_0)} \| (\psit, \Sigt)(t_0) \|
    \\
    &\quad
    + \rho_2 [\, {\rm e}^{- \lambda t} \,] * [\, \| (\Pi_{\cWp}^{\cW} w, \eta) (t) \| \,]
\end{align*}
where $*$ denotes the convolution for signals defined over $[t_0, \infty)$.
The result then follows from the fact that the convolution of a decaying exponential with a vanishing signal is vanishing, and the fact that the convolution of two decaying exponentials is also a decaying exponential.
\end{itemize}
\end{proof}

\section{Conclusion}

We presented {\em adaptive load balancing}, a framework that allows an optimal steady-state control specification to be incorporated into adaptive control problems, while also ensuring zero steady-state error. The steady-state error requirement is transformed to an affine constraint on the steady-state parameter, thus enabling a unified treatment of both error regulation and cost minimization using standard optimization techniques. One difficulty lies in the fact that the affine constraint $\psi + \cWp$ depends not only on an unknown parameter $\psi$, but also on the unknown non-PE subspace $\cWp$, such that the latter must be learned online. To overcome this difficulty while also minimizing a quadratic cost, we generalized the subspace estimator and the $\mu$-modification of \cite{MEJIA25_TAC} to utilize a PE decomposition that performs an oblique decomposition of the regressor space.
Four applications were presented to showcase the potential of ALB. 
Future work involves broadening the class of cost functions and expanding the type of optimization problems considered. The latter can include multi-level, multi-objective, multi-agent, or game theoretic problems, to name a few.

\section*{References}
\vspace{-0.5cm}

\bibliographystyle{IEEEtran}
\bibliography{proposal}

\end{document}